\documentclass[11pt,a4paper]{article}
\usepackage[T1]{fontenc}
\usepackage[utf8]{inputenc}
\usepackage{lmodern}
\usepackage[margin=2.5cm]{geometry}
\usepackage{microtype}
\usepackage{amsmath,amssymb}
\usepackage{graphicx}
\usepackage{array,booktabs,ragged2e}
\usepackage[table]{xcolor}
\usepackage{pdfpages}
\usepackage[font=small,labelfont=bf,labelsep=period]{caption}
\usepackage[section]{placeins}
\usepackage{authblk}
\usepackage{url}
\usepackage[colorlinks,allcolors=blue!50!black]{hyperref}

\newenvironment{refs}{\small\begin{list}{}{\setlength{\leftmargin}{1.5em}\setlength{\itemindent}{-1.5em}%
\setlength{\itemsep}{2pt}\setlength{\parsep}{0pt}}}{\end{list}}
\hypersetup{pdftitle={Mapping Nanodomains with Weak Reflections in Low-Dose 4D-SCED of Organic Solar-Cell Blends by Energy Filtering and Noise-Normalized Methods},pdfauthor={Mingjian Wu, Irene Kraus, Konstantin Dengel, Philipp Pelz, Erdmann Spiecker}}
\title{Mapping Nanodomains with Weak Reflections in Low-Dose 4D-SCED of Organic Solar-Cell Blends by Energy Filtering and Noise-Normalized Methods}
\author[1,*]{Mingjian Wu}
\author[1]{Irene Kraus}
\author[1]{Konstantin Dengel}
\author[1]{Philipp Pelz}
\author[1]{Erdmann Spiecker}
\affil[1]{Institute of Micro- and Nanostructure Research (IMN) and Center for Nanoanalysis and Electron Microscopy (CENEM), Department of Materials Science, Friedrich-Alexander-Universit\"at Erlangen-N\"urnberg, Cauerstra\ss{}e 3, 91058 Erlangen, Germany}
\affil[*]{Corresponding author: \href{mailto:mingjian.wu@fau.de}{mingjian.wu@fau.de}}
\date{}
\begin{document}
\maketitle
\begin{abstract}
Ordered nanodomains in organic solar-cell blends can be mapped by scanning electron diffraction, but their lamellar reflections are weak, lie on the inelastic background near the unscattered beam and receive few counts. We use a fast hybrid-pixel detector behind a post-column imaging energy filter to record zero-loss filtered patterns at every probe position. Oriented crystallites are detected with two noise-normalized methods, the two-fold azimuthal harmonic of each ring and a likelihood-ratio test that fits the expected arc shape, and compared with virtual dark-field sectors and polar peak finding under one false-alarm rule. In polythiophene:fullerene films at equal dose, energy filtering raised detections of weak higher-order and as-cast lamellar reflections 1.5--2.3-fold; for strong reflections the gain ranged from the variation between areas to about twice the dose, depending on the noise reference. Normalized by the counting noise, sector dark-field analysis matched the harmonics and detected several times more than other established methods. The likelihood-ratio test detected 20--40\% more and, for narrow arcs like the measured ones, needed about a third less dose. Its two-pair extension found a second crystallite within about 17 nm in a fifth of the annealed-film detections. Detection fractions are lower bounds, comparable only at equal dose.

\end{abstract}

\section*{Introduction}
\addcontentsline{toc}{section}{Introduction}
The power conversion efficiency of organic solar cells has passed 20\% with blends of polymer donors and non-fullerene acceptors (NFAs). Besides the design of new donor and acceptor molecules, these gains have been attributed to the nanoscale morphology of the blend: fibrils of 20--30 nm, the purity of donor and acceptor domains, and a molecularly mixed phase between them (Zhu et al., 2022; Chaney et al., 2022). This morphology is inferred mostly from ensemble X-ray scattering measurements. Grazing-incidence diffraction gives ensemble crystallinity and orientation but no local structure information, and resonant soft X-ray scattering gives domain spacings whose contrast mixes composition with orientation and roughness (DeLongchamp, 2025). In the transmission electron microscope (TEM), donor and acceptor have almost no mass contrast, and their spectroscopic fingerprints are weak and need doses that the materials do not tolerate (Pfannm\"oller et al., 2015; K\"ontges et al., 2020). A real-space map of which component is ordered where, on the scale of a few to tens of nanometers and within the dose budget of these films, is highly challenging and still missing.

Electron diffraction can provide this contrast, because donor and acceptor crystallize with different spacings of packing order (i.e., their lamellar, backbone and $\pi$--$\pi$ packing). Four-dimensional scanning transmission electron microscopy (4D-STEM) records a diffraction pattern at every probe position (Ophus, 2019) and maps the orientation of lamellar and $\pi$--$\pi$ stacking in organic semiconductors and conjugated polymers (Panova et al., 2016, 2019; Bustillo et al., 2021; Balhorn et al., 2022; Tsarfati et al., 2025). Four-dimensional scanning confocal electron diffraction (4D-SCED) is a more dose-efficient setup which uses a defocused, nearly parallel probe that spreads the dose over a few nanometers while the pattern is recorded in the confocal plane (Wu et al., 2022); with a hybrid-pixel detector it maps organic films below the critical dose for structural damage of a few to about 15 e\textsuperscript{$-$} \AA{}\textsuperscript{$-$2} (Wu et al., 2023; Kraus et al., 2026), and it has been combined with three-dimensional electron diffraction to resolve the structure of fullerene-based blends (Kraus et al., 2026). In all these blends the fullerene acceptor appears as an isotropic halo. In NFA blends, both components order: e.g., in PM6:L8-BO, the donor (100) reflection and the strongest low-angle reflection of the acceptor lie at q = 1/d of about 0.48 and 0.61 nm\textsuperscript{$-$1}, only 0.13 nm\textsuperscript{$-$1} apart and close to the unscattered beam (Li et al., 2021; Chen et al., 2024), and in PM6:Y6 the lamellar reflections of the two components lie so close that the radial intensity profiles show them as one peak with a shoulder (Steinberger et al., 2026). Throughout this paper, we use q = 1/d.

Two obstacles stand between such data and a donor:acceptor map. The first is the inelastic background. The inelastic mean free path of a polymer at typical TEM operating voltages is about 100 nm (Chou \& Libera, 2003), so a third to a half of the electrons transmitted by a film of 40--100 nm have lost energy, mostly to plasmon excitation. These electrons are scattered into small angles and form a tail around the unscattered (zero) beam (ZB) that covers exactly the lamellar reflections (Egerton, 2011; Beyer et al., 2020; Robert et al., 2022). Zero-loss filtering removes them and has improved low-dose cryogenic 4D-STEM of thick biological crystals (Houben et al., 2025), but it has not been quantified for 4D-STEM of organic semiconductors. The second obstacle is the detection of diffraction signals in noisy, low-dose datasets. Ordered regions of a few to a few tens of nanometers are buried in the film, and the dose limit (Leijten et al., 2017; Kuei \& Gomez, 2021; Kraus et al., 2026) leaves only a few counts per (detector) pixel in each reflection. Established analyses either integrate virtual dark-field (vDF) sectors of a reflection (Wu et al., 2022) or find intensity peaks in each pattern (Savitzky et al., 2021; Tsarfati et al., 2025), and peak finding is further perturbed by the static anisotropy of the ZB. Machine-learning approaches have been introduced recently, for example a neural network trained on simulated patterns that locates Bragg peaks in nanobeam diffraction of semicrystalline polymers (Marchese et al., 2026), and self-supervised denoising followed by unsupervised, rotation-invariant component analysis for orientation mapping of noisy 4D-STEM data (Kamijo et al., 2026). None of these approaches ties its detection threshold to a measured noise level, so the rate of false detections is not known.

The statistical tools for this problem exist. Azimuthal Fourier analysis of diffraction rings underlies angular-correlation and fluctuation methods for disordered matter (Treacy et al., 2005; Wochner et al., 2009; Liu et al., 2013), and azimuthal harmonics on radial shells are used for template-based orientation mapping in 4D-STEM (Ophus et al., 2022; You et al., 2026); the modulus of the first circular harmonic is the Rayleigh test of circular statistics (Mardia \& Jupp, 2000); and matched filters and likelihood-ratio tests are the basis of particle detection in cryogenic electron microscopy (Sigworth, 2004), as statistical decision rules are for the detection of atom columns in scanning transmission electron microscopy (STEM) images (Fatermans et al., 2019). What is needed for low-dose orientation mapping is to calibrate such statistics against the actual noise of the data, which deviates from Poisson statistics, and against the anisotropic ZB, which mimics reflections at small angles.

Here we address both obstacles. We use a fast hybrid-pixel detector at the exit of a post-column imaging energy filter (Kahl et al., 2019), which records a zero-loss filtered diffraction pattern at every probe position at high speed. As a model we use annealed poly(3-hexylthiophene):[6,6]-phenyl-C\textsubscript{71}-butyric acid methyl ester (P3HT:PC\textsubscript{71}BM). In this blend the fullerene gives only an isotropic halo, so every oriented low-angle arc belongs to one phase, P3HT, whose (100) reflection lies at the same small angles and in the same ZB tail as the lamellar reflections of NFA blends, and its structure is known from three-dimensional electron diffraction of the same films (Kraus et al., 2026). Filtering and detection can thus be tested on one oriented phase of known structure before two phases have to be told apart. On this film we quantify the benefit of energy filtering at equal dose, first with the established vDF analysis. We then introduce two noise-normalized peak detection methods, which report the oriented signal of each pattern in units of a noise level measured from the data themselves and model the ZB contribution: radial harmonics, and a generalized likelihood-ratio test (GLRT) from signal detection theory, which fits the expected arc shape with the same noise and ZB model. We compare them on identical data with vDF sectors as published, with polar peak finding per pattern as in py4DSTEM, and with versions of both that use the same pooling and noise normalization, all under one false-alarm rule that we check in a second reflection-free band. Because the true crystallites in a real film are unknown, we also add synthetic crystallite reflections to the measured data, with the arc width of the measured crystallites and strengths that span the detection limit, and count how many of them each method recovers. Finally, we apply filtered data and the better methods to a more challenging case, an as-cast P3HT:PC\textsubscript{71}BM film in which the ordered domains are small and rare, and test how often two crystallites overlap in one pattern. We close with what this means for donor:acceptor discrimination in NFA blends.

\section*{Materials and Methods}
\addcontentsline{toc}{section}{Materials and Methods}
\subsection*{Specimens}
\addcontentsline{toc}{subsection}{Specimens}
P3HT:PC\textsubscript{71}BM films were prepared as described by Kraus et al. (2026). P3HT (Sigma-Aldrich, M\textsubscript{w} 20--45 kg mol\textsuperscript{$-$1}) and PC\textsubscript{71}BM (Solenne, $\geq$ 99\%) were dissolved separately in chloroform, mixed 1:1 by weight and spin-coated at 2000 rpm under inert gas onto glass covered with a doctor-bladed PEDOT:PSS layer. The films were floated off on water and picked up with Ni lacey-carbon grids. One film was investigated as cast and one after annealing for 10 min at 150 \textdegree{}C on a hot plate (annealed). The annealed film has more and larger ordered domains; experimental conditions and data analysis were first optimized on it and then applied to the as-cast film, which is more challenging because its ordered regions are fewer and smaller. In P3HT, crystallites with the $\pi$--$\pi$ stacking normal to the film (face-on with respect to the substrate) have their lamellar (h00) planes parallel to the beam at normal incidence and give the (h00) reflections; edge-on crystallites give the $\pi$--$\pi$ (010) reflection. The backbone repeat (c $\approx$ 0.78 nm, two thiophene rings) adds the (002) and ($\pm$102) reflections, at d $\approx$ 0.38--0.39 nm in the same radial band as (010); their share of the (010)-band detections is tested in the Results.

\subsection*{Instrument and acquisition}
\addcontentsline{toc}{subsection}{Instrument and acquisition}
All data were acquired on a Thermo Fisher Scientific Spectra 200 operated at 200 kV. The Gatan Continuum spectrometer of the instrument was replaced by a CEOS Energy Filtering and Imaging Device (CEFID; Kahl et al., 2019). Two detectors are mounted at the exit of the filter (Fig. 1A): a DECTRIS ELA hybrid-pixel detector and a DECTRIS ARINA hybrid-pixel detector (192 $\times$ 192 pixels of 100 \textmu{}m, 450 \textmu{}m Si sensor) for fast 4D-STEM, so that every diffraction pattern of a scan passes the energy-selecting slit before detection. The ARINA counting threshold is set automatically to 37 keV for 200 keV electrons, for which the manufacturer gives an average event multiplicity of 1.51 counts per electron (DECTRIS, 2024); the unfiltered scans recorded 1.60--1.66 counts per incident electron (Table 1), consistent with this value within the accuracy of the probe current measured in vacuum. The count-rate correction of the detector was applied. The CEFID and the DECTRIS detectors are controlled by the CEOS Panta Rhei (PR) software on a dedicated workstation connected to the microscope network, which is also used for the optical alignment of the spectrometer. The ARINA is additionally connected to a second workstation running the DECTRIS NOVENA software for 4D-SCED acquisition.

\begin{figure}[tbp]
\centering
\includegraphics[width=\linewidth]{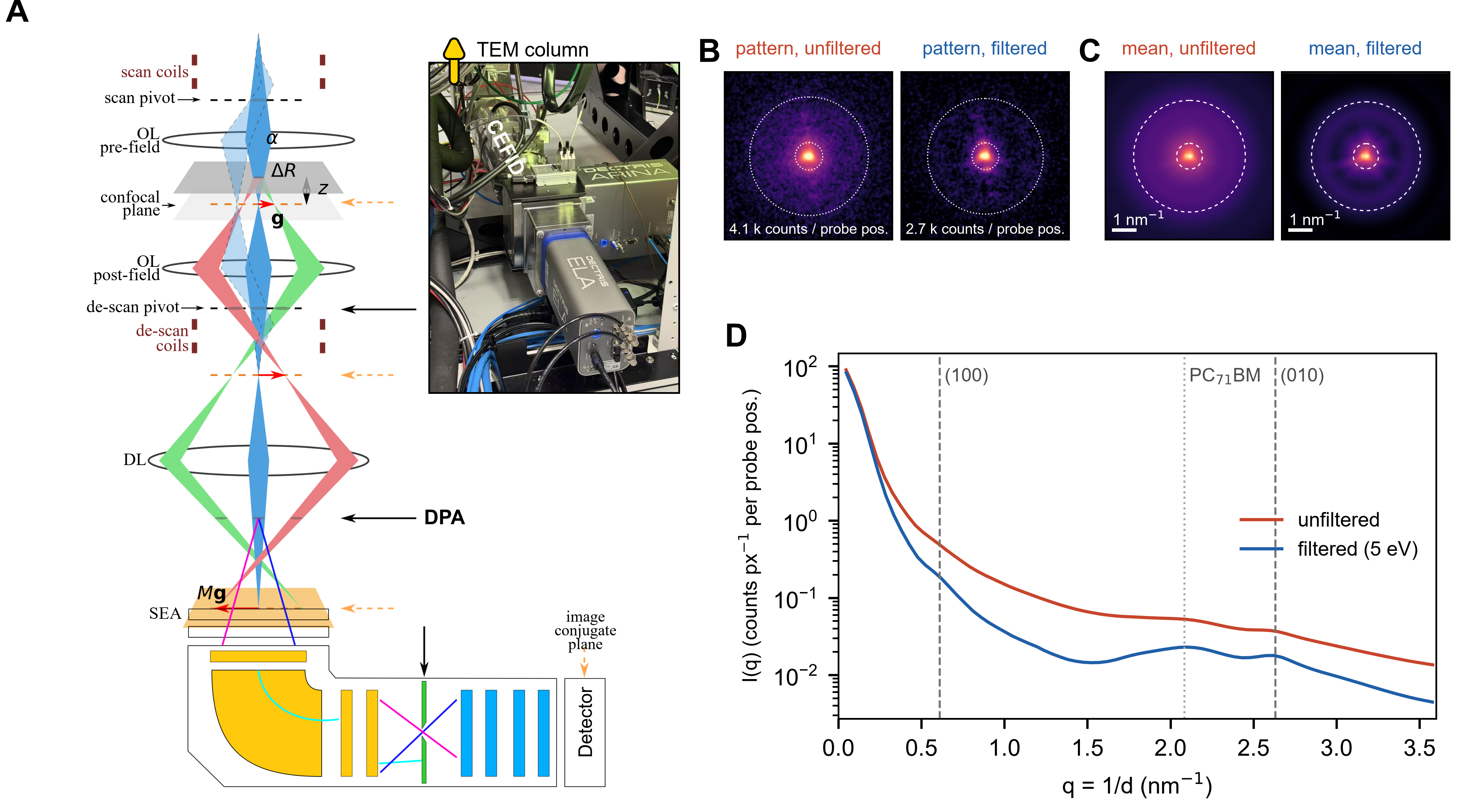}
\setcounter{figure}{0}
\caption{Energy-filtered 4D-SCED. (A) Ray diagram on the Spectra 200 (adapted from Wu et al. (2022), CC BY 4.0): the specimen is raised by z $\approx$ 5 \textmu{}m above the probe cross-over, so that the probe of semi-convergence angle $\alpha$\textsubscript{c} illuminates a disc of diameter $\Delta$R = 2z$\alpha$\textsubscript{c} on it; the projector images the confocal plane through the CEFID imaging energy filter, whose energy-selecting slit removes inelastically scattered electrons before the ELA and ARINA detectors at the filter exit. OL, objective lens; DL, diffraction lens; \textit{g}, reciprocal lattice vector, and \textit{Mg}, its image; DPA, differential pumping aperture; SEA, spectrometer entrance aperture; orange dashed arrows: the confocal plane and the planes conjugate to it, in which the diffraction pattern is formed, down to the detector; red arrows: \textit{g} and its images. Right: photograph of the system with the ARINA and ELA detectors. (B) Diffraction patterns of the annealed P3HT:PC\textsubscript{71}BM film at the same dose, unfiltered and filtered (5 eV): sum of 3 $\times$ 3 neighboring patterns (each binned 2 $\times$ 2) at the position of the strongest single (100) Friedel pair in the scan, logarithmic scale; dotted circles mark the (100) and (010) reflections; counts per raw probe position (one quarter of the counts per binned pattern in Table 1). (C) Mean patterns of the same scans after shifting every pattern to its own ZB center, same logarithmic scale for F and U; dashed circles as in (B). (D) Azimuthally averaged intensity I(q) per detector pixel and probe position of the centered means, not normalized; dashed lines: P3HT (100) and (010), dotted line: PC\textsubscript{71}BM.}
\label{fig:1}
\end{figure}
\begin{table}[tbp]
\centering
\setcounter{table}{0}
\caption{Datasets used in this work (as-cast film in recording order). All scans: 200 kV, room temperature, 33.3 \textmu{}s per pattern, 512 $\times$ 512 probe positions, specimen raised by z $\approx$ 5 \textmu{}m, probe current 12 pA in vacuum ($\approx$ 2.5 $\times$ 10\textsuperscript{3} electrons per raw probe position, 10.0 $\times$ 10\textsuperscript{3} per binned pattern). F, filtered (5 eV zero-loss slit); U, unfiltered. Counts per 2 $\times$ 2-binned pattern; the unfiltered scans recorded 1.60--1.66 counts per incident electron. $\Delta$q: reciprocal-space pixel size from the internal calibration on the $\pi$--$\pi$ (010) reflection. Filtered and unfiltered scans of one film were recorded at equal dose; the two films at different steps. The extra annealed areas have no unfiltered partner. The annealed pair and the as-cast pair are the datasets published with this work.}
\label{tab:1}
\footnotesize
\setlength{\tabcolsep}{3pt}
\begin{tabular}{@{}>{\RaggedRight\arraybackslash}p{\dimexpr 0.2358\linewidth-2\tabcolsep\relax}>{\RaggedRight\arraybackslash}p{\dimexpr 0.2439\linewidth-2\tabcolsep\relax}>{\RaggedRight\arraybackslash}p{\dimexpr 0.0732\linewidth-2\tabcolsep\relax}>{\RaggedRight\arraybackslash}p{\dimexpr 0.0976\linewidth-2\tabcolsep\relax}>{\RaggedRight\arraybackslash}p{\dimexpr 0.1138\linewidth-2\tabcolsep\relax}>{\RaggedRight\arraybackslash}p{\dimexpr 0.1138\linewidth-2\tabcolsep\relax}>{\RaggedRight\arraybackslash}p{\dimexpr 0.1220\linewidth-2\tabcolsep\relax}@{}}
\toprule
\textbf{Film} & \textbf{Dataset} & \textbf{Mode} & \textbf{Step (nm)} & \textbf{Dose (e$^{-}$ \AA{}$^{-2}$)} & \textbf{Counts (10$^{3}$)} & \textbf{$\Delta$q (10$^{-2}$ nm$^{-1}$)} \\ \midrule
annealed & P3HT\_\allowbreak{}TA10min & F & 3.076 & 2.6 & 11.0 & 4.77 \\
annealed & P3HT\_\allowbreak{}TA10min\_\allowbreak{}0001 & U & 3.076 & 2.6 & 16.6 & 4.65 \\
annealed (extra area) & P3HT\_\allowbreak{}10min & F & 2.734 & 3.3 & 10.4 & 4.55 \\
annealed (extra area) & P3HT\_\allowbreak{}10min\_\allowbreak{}0001 & F & 2.734 & 3.3 & 10.8 & 4.36 \\
as-cast (replica) & P3HT\_\allowbreak{}WO & F & 2.734 & 3.3 & 10.7 & 4.15 \\
as-cast (replica) & P3HT\_\allowbreak{}WO\_\allowbreak{}0001 & F & 2.734 & 3.3 & 10.2 & 4.09 \\
as-cast & P3HT\_\allowbreak{}WO\_\allowbreak{}0002 & F & 2.734 & 3.3 & 10.4 & 4.10 \\
as-cast & P3HT\_\allowbreak{}WO\_\allowbreak{}0003 & U & 2.734 & 3.3 & 16.0 & 4.12 \\
as-cast (replica) & P3HT\_\allowbreak{}WO\_\allowbreak{}0004 & U & 2.734 & 3.3 & 16.1 & 4.15 \\
as-cast (replica) & P3HT\_\allowbreak{}WO\_\allowbreak{}0005 & F & 2.734 & 3.3 & 10.4 & 4.18 \\
\bottomrule
\end{tabular}
\end{table}
4D-SCED was performed as described by Wu et al. (2022) (Fig. 1A): in microprobe STEM mode with a nominal semi-convergence angle $\alpha$\textsubscript{c} of 0.85 mrad (not measured for these sessions), the specimen was raised by a nominal z $\approx$ 5 \textmu{}m above the probe cross-over, which gives a probe footprint (diameter) of $\Delta$R = 2z$\alpha$\textsubscript{c} $\approx$ 8.5 nm, and the projector system imaged the confocal plane through the filter onto the detector. Since the camera length of 4D-SCED scales with z, the internal calibrations (Table 1) show that z, and with it $\Delta$R, differed by about 15\% between the two films; the footprint, the dose per footprint and the spatial resolution given below are nominal values. Patterns were recorded with a frame time of 33.3 \textmu{}s for 512 $\times$ 512 probe positions. For P3HT:PC\textsubscript{71}BM the probe current was 12 pA in vacuum, i.e. \textasciitilde{}2.5 $\times$ 10\textsuperscript{3} electrons per probe position (0.44 e\textsuperscript{$-$} \AA{}\textsuperscript{$-$2} within the nominal footprint), and the scan step was 3.08 nm (annealed) and 2.73 nm (as-cast). The scan is thus oversampled relative to the footprint and gives 2.6 and 3.3 e\textsuperscript{$-$} \AA{}\textsuperscript{$-$2} per scan. Energy-filtered selected-area electron diffraction (EF-SAED) dose series of the same films gave critical doses of about 5--15 e\textsuperscript{$-$} \AA{}\textsuperscript{$-$2}, with the (100) reflection fading before $\pi$--$\pi$ stacking (Kraus et al., 2026), so every fresh area was scanned once.

For energy-filtered (F) scans, the beam was first spread by the condenser lenses to illuminate a vacuum region homogeneously; the zero-loss peak was located and the non-isochromaticity (NI) of the filter was tuned in PR to below 0.5 eV (RMS). The beam was then refocused, and the projector setting (equivalent to the camera length in 4D-SCED) was not changed afterwards, to avoid shifting the differential pumping aperture plane and thus to keep the NI tuning stable. All F scans used a 5 eV slit centered on the zero-loss peak; for unfiltered (U) scans the slit was retracted and all other settings were kept.

Because each area tolerates a single scan, F and U data were taken on separate, nearby areas of the same film. The datasets are listed in Table 1. On the as-cast film six areas were recorded in the order F, F, F, U, U, F; one F/U pair is analyzed in detail and the others serve as replicas. The annealed film has one F/U pair at 3.08 nm step and two further F areas recorded at 2.73 nm step, which show the variation between areas but have no unfiltered partner. All F/U comparisons are made within one film at equal dose; the two films were scanned at different steps and doses.

\subsection*{Pre-processing and calibration}
\addcontentsline{toc}{subsection}{Pre-processing and calibration}
Each pattern was multiplied by the detector flat field stored with the data, and the few dead pixels were replaced by the median of their neighbors. Patterns were binned 2 $\times$ 2 in real space (probe pitch 6.15 nm for the annealed and 5.47 nm for the as-cast film, still oversampled compared with the footprint), and the binned rows and columns affected by the scan fly-back were discarded, leaving 250 $\times$ 240 patterns per scan. The patterns were mirrored left--right to match the detector orientation used before (Wu et al., 2022); all azimuths and orientations below refer to this detector frame (as displayed in Fig. 1B), without a rotation to the scan axes. The ZB center of every pattern was determined as the center of mass of the pixels above 25\% of the maximum near the mean ZB position; it varied by 0.5--3 pixels (standard deviation) because of imperfect de-scan. Every pattern was then resampled onto a polar grid around its own center (1 pixel $\times$ 5\textdegree{}, 96 $\times$ 72 bins, linear splitting of each detector pixel between neighboring radii), which is the input of all methods and of all numbers in Tables 2--4; the per-bin spectra (Figs. 2F and 4F) are computed with equation (1) directly from the detector pixels, which gives the same noise factors within a few percent.

\begin{figure}[tbp]
\centering
\includegraphics[width=\linewidth]{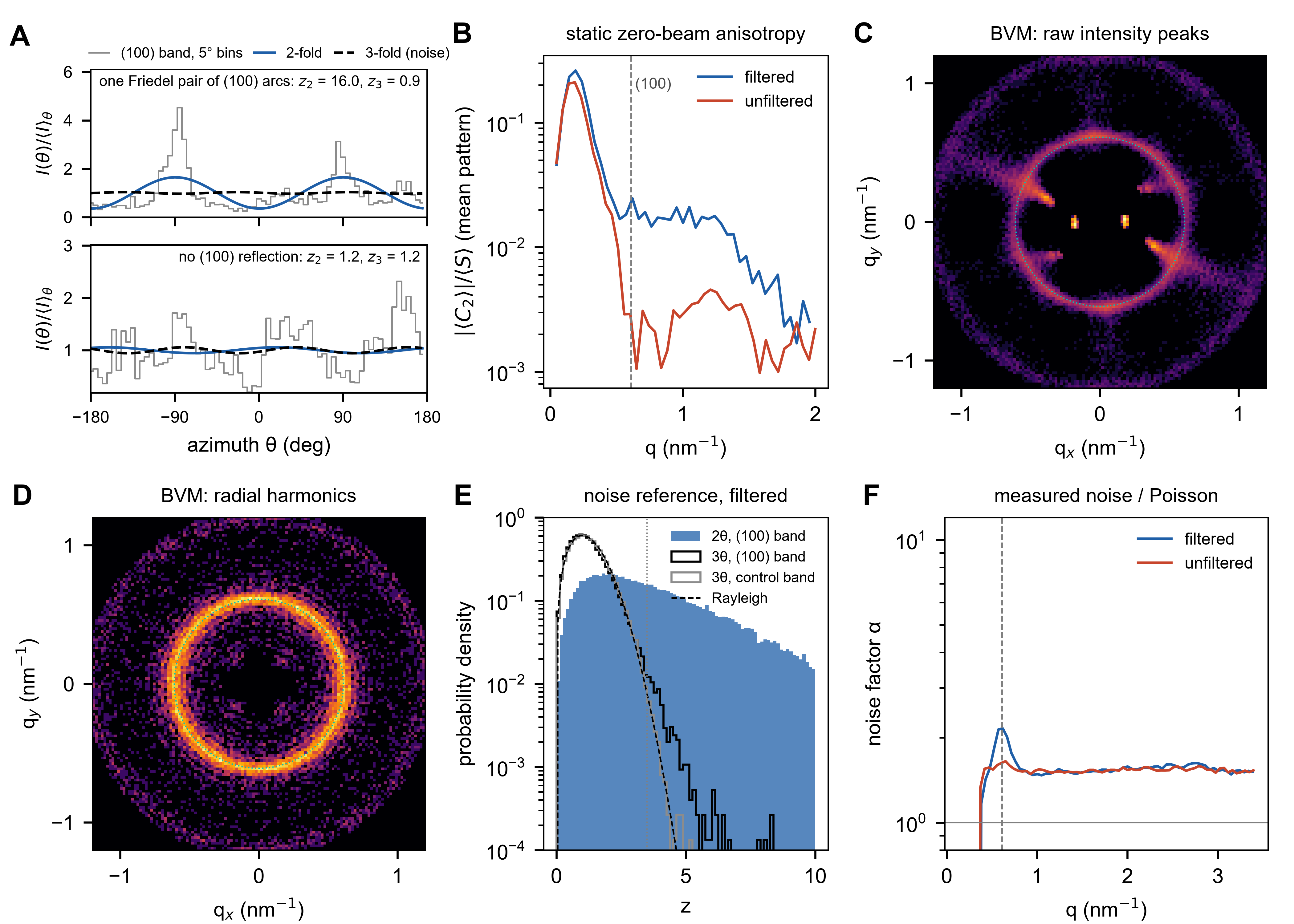}
\setcounter{figure}{1}
\caption{Radial harmonics, noise reference and ZB treatment, annealed P3HT:PC\textsubscript{71}BM. (A) Azimuthal intensity profiles I($\theta$) of the (100) band of two filtered patterns (3 $\times$ 3 sums, 5\textdegree{} bins, per detector pixel), relative to their azimuthal mean $\langle$I$\rangle$\textsubscript{$\theta$}, so that 1 means isotropic, with their two-fold harmonic (signal) and three-fold harmonic (noise reference), each drawn as 1 + 2|\textit{c}\textsubscript{m}| cos(\textit{m}$\theta$ $-$ arg \textit{c}\textsubscript{m}), where \textit{c}\textsubscript{m} = C\textsuperscript{(m)}/S after removal of the mean-pattern anisotropy; on average such a sum contains 2600 counts in the (100) band (unfiltered: 7300); top, one Friedel pair of (100) arcs (z\textsubscript{2} = 16, z\textsubscript{3} = 0.9; detected); bottom, no (100) reflection (z\textsubscript{2} $\approx$ z\textsubscript{3} $\approx$ 1.2; not detected); z of the plotted sums. (B) Static two-fold anisotropy |$\langle$C\textsuperscript{(2)}$\rangle$|/$\langle$S$\rangle$ of the dataset-mean pattern, filtered and unfiltered; dashed line: (100). (C, D) Bragg vector maps of all detections within $\pm$1.2 nm\textsuperscript{$-$1} of the filtered scan (every second pattern in both directions), logarithmic scale: (C) local maxima of the raw polar intensity after background subtraction, (D) radial harmonics with average-anisotropy removal and ZB-core model; threshold set for 0.02 detected maxima per pattern in the control band (two Friedel spots per false pair, i.e. 1\% false pairs); dotted circle: (100). (E) Distributions of z in the (100) band of the filtered scan for the two-fold and the three-fold harmonic, of the three-fold harmonic in the reflection-free control band, and the Rayleigh distribution expected for noise; dotted line: z = 3.5. (F) Noise factor $\alpha$ per radial bin with the ZB-core model, filtered and unfiltered.}
\label{fig:2}
\end{figure}
Because the effective camera length of 4D-SCED depends on the height of the specimen under the defocused probe, every scan was calibrated internally on the maximum of the $\pi$--$\pi$ (010) anisotropy, d\textsubscript{010} = 0.38 nm (pixel sizes in Table 1). The global reference is EF-SAED of the same films, which gives the mean (h00) and (010) spacings. All analyses sum over radial bands, i.e. windows of q in the polar patterns, defined in reciprocal space (nm\textsuperscript{$-$1}): (100) 0.52--0.70, (200) 1.13--1.33, (300) 1.70--1.90, (010) 2.50--2.80, a reflection-free control band 1.45--1.60, and a second reflection-free band (control2) 0.85--1.00, closer to the ZB, used only to check the false-alarm rate. Each reflection band is centered on the spacing measured by EF-SAED and is about as wide as the radial width of the reflection, which in 4D-SCED is at least the full width at half maximum of the ZB spot (0.18 nm\textsuperscript{$-$1}, see below); the control bands lie between the P3HT reflections.

\subsection*{Radial harmonics and noise reference}
\addcontentsline{toc}{subsection}{Radial harmonics and noise reference}
We first assume that each probe position sees at most one ordered crystallite per reflection, i.e. that the crystallites are small and do not overlap along the beam; how often this assumption fails is tested with a two-pair model (see below and Results). A crystallite whose lattice planes lie parallel to the beam contributes a pair of Friedel-related arcs to a diffraction ring, at azimuths $\varphi$ and $\varphi$ + 180\textdegree{}. Rather than searching for these arcs as intensity maxima, we measure how much of each ring is concentrated into such a pair. Around its ZB center, the intensity \textit{I}\textsubscript{p} of detector pixel \textit{p} of pattern \textit{i} is distributed onto 1-pixel radial bins \textit{r} with weights \textit{u}\textsubscript{p}(\textit{r}), and the radial profile and the azimuthal harmonics of order \textit{m} are computed:
\begin{equation}
S_i(r) = \sum_p u_p(r)\, I_{ip}, \qquad C_i^{(m)}(r) = \sum_p u_p(r)\, I_{ip}\, \exp(\mathrm{i}\, m\, \theta_p), \qquad m = 2, 3
\tag{1}
\end{equation}
\noindent where $\theta$\textsubscript{p} is the azimuth of pixel \textit{p}. An isotropic ring gives C\textsuperscript{(2)} = 0; a pair of arcs at $\varphi$ gives C\textsuperscript{(2)} $\propto$ exp(2i$\varphi$), whose modulus measures the oriented intensity and half of whose phase gives the direction of the reciprocal lattice vector (Fig. 2A, top); a ring without a reflection gives a C\textsuperscript{(2)} at the noise level (Fig. 2A, bottom). The harmonics are linear in the counts, so an isotropic background contributes noise but no signal, and C\textsuperscript{(2)} sums all the counts of both arcs into one complex number, whatever their exact shape. Two pairs at $\varphi$\textsubscript{1} and $\varphi$\textsubscript{2} add as vectors: C\textsuperscript{(2)} then points between them, along their bisector if they are equally strong, and its modulus is reduced by |cos($\varphi$\textsubscript{1} $-$ $\varphi$\textsubscript{2})|, so two equal pairs 90\textdegree{} apart cancel. After removal of the ZB contribution (next section), C\textsuperscript{(2)} and S of pattern \textit{i} are replaced by weighted sums over neighboring patterns \textit{j}, with Gaussian weights \textit{g}\textsubscript{ij} ($\sigma$\textsubscript{xy} = 1 probe pitch, $\Sigma$\textsubscript{j} \textit{g}\textsubscript{ij} = 1), which pool the patterns of one crystallite, and summed over the radii of a band. The signal-to-noise ratio is

\begin{equation}
z_i = \frac{\left|\sum_{r \in \mathrm{band}} \sum_j g_{ij}\, \tilde{C}_j^{(2)}(r)\right|}{\left[\alpha \sum_j g_{ij}^2\, S_j / 2\right]^{1/2}}, \qquad S_j = \sum_{r \in \mathrm{band}} S_j(r)
\tag{2}
\end{equation}
For Poisson counts, the real and imaginary parts of C\textsuperscript{(2)} are sums of many independent terms I cos 2$\theta$ and I sin 2$\theta$; they are therefore Gaussian with zero mean (without signal) and variance S/2 each, because cos\textsuperscript{2} 2$\theta$ and sin\textsuperscript{2} 2$\theta$ average to 1/2 over the ring ($\alpha$ = 1). Within a band the linear splitting of pixels between radii cancels, so S is the variance; per radial bin the split-pixel variance $\Sigma$\textsubscript{p} u\textsubscript{p}\textsuperscript{2} I\textsubscript{p} is used instead. The modulus of such a complex Gaussian variable, divided by the standard deviation of its parts, follows a Rayleigh distribution, p(z) = z exp($-$z\textsuperscript{2}/2), with $\langle$z\textsuperscript{2}$\rangle$ = 2 and P(z > 3.5) = exp($-$3.5\textsuperscript{2}/2) = 0.22\% (Kay, 1998; Goodman, 2015); the 2 counts the two independent noise components, real and imaginary. With a true oriented signal of amplitude \textit{s} in the same units, the noise adds to both components independently of the signal, and $\langle$z\textsuperscript{2}$\rangle$ = \textit{s}\textsuperscript{2} + 2. Real data deviate from Poisson statistics: a hybrid-pixel detector registers one electron in more than one pixel, and the ZB fluctuates from pattern to pattern. The three-fold harmonic C\textsuperscript{(3)} provides a measured noise reference for both. Kinematic diffraction from a thin film is centrosymmetric, so its intensity contains only even harmonics, and C\textsuperscript{(3)} contains only noise and non-centrosymmetric fluctuations. We therefore set $\alpha$ to the mean of |$\Sigma$\textsubscript{band} C\textsuperscript{(3)}|\textsuperscript{2} divided by its Poisson expectation, evaluated in the same band of the same dataset after the same processing. With this $\alpha$, the z distribution of the three-fold harmonic follows the Rayleigh distribution in the reflection-free bands and, in the reflection bands, up to z $\approx$ 3.5 (Fig. 2E); only in the (100) band of the filtered annealed scan is its tail heavier (0.8\% above 3.5 instead of 0.22\%), because of a three-fold ZB component (Results). Away from the ZB, the measured $\alpha$ was 1.5--1.6 per radial bin and 1.7--2.0 per band in filtered and unfiltered data alike (Fig. 2F). This is consistent with charge sharing in the 450 \textmu{}m Si sensor: for clusters of \textit{M} counts per electron the variance of a sum of counts exceeds its mean by the factor $\langle$\textit{M}\textsuperscript{2}$\rangle$/$\langle$\textit{M}$\rangle$, which for an average multiplicity of 1.51 (DECTRIS, 2024) and clusters of one to three counts lies between 1.7 and 2.0. Splitting a cluster between two radial bins lowers the factor per bin, and a band sum collects the whole cluster. Without this factor, a fixed Poisson threshold of z = 3.5 would give a false-alarm rate of about 4\% instead of 0.22\% at $\alpha$ $\approx$ 1.85.

We report the fraction of patterns above the detection threshold and the mean excess $\langle$z\textsuperscript{2}$\rangle$ $-$ 2, i.e. the mean of \textit{s}\textsuperscript{2}, the squared signal-to-noise ratio of the orientation signal, which is zero for noise only. Per radial bin, $\langle$z\textsuperscript{2}$\rangle$ $-$ 2 gives an anisotropy spectrum (shown in the Results): zero where a ring is isotropic and peaked at reflections that form arcs, independent of the isotropic background underneath. Because signal and variance both scale with dose, $\langle$z\textsuperscript{2}$\rangle$ $-$ 2 is proportional to dose, and at equal specimen dose
\begin{equation}
\eta = \frac{\langle z^2 \rangle_\mathrm{F} - 2}{\langle z^2 \rangle_\mathrm{U} - 2}
\tag{3}
\end{equation}
\noindent is the factor by which the unfiltered dose would have to be raised to match the filtered result (effective dose factor), provided that the specimen is not damaged during the exposure. $\eta$ was evaluated only when $\langle$z\textsuperscript{2}$\rangle$\textsubscript{U} $-$ 2 > 0.3. Because F and U were recorded on different areas, $\eta$ also contains the difference between the two areas.

\subsection*{Zero-beam treatment}
\addcontentsline{toc}{subsection}{Zero-beam treatment}
In 4D-SCED the detector images the plane conjugate to the probe cross-over, so the ZB is a compact spot rather than a disc (Wu et al., 2022). In our data its intensity falls to half of its maximum at 0.09 nm\textsuperscript{$-$1} from the center and to 1\% at about 0.3 nm\textsuperscript{$-$1}, followed by an extended tail, and the P3HT (100) band lies only 11--15 (annealed) and 13--17 (as-cast) detector pixels from the center. Any anisotropy of the ZB therefore enters the (100) band directly. Because of residual two-fold astigmatism, the ZB is not perfectly round: the dataset-mean pattern has a two-fold anisotropy |$\langle$C\textsuperscript{(2)}$\rangle$|/$\langle$S$\rangle$ of up to 20--25\% in the ZB core and still 11\% at 4--10 pixels in the filtered scan (Fig. 2B). In addition, an imperfect (and slightly contaminated) condenser aperture and residual three-fold astigmatism in microprobe mode produce a star of spikes around the ZB. The ZB shape also fluctuates from pattern to pattern with residual de-scan, centering errors and local thickness, and its peak, about 10\textsuperscript{2} counts per pixel and frame (a few 10\textsuperscript{6} counts s\textsuperscript{$-$1} per pixel), is count-rate corrected, so the counts in the ZB core are not Poisson-distributed. Without treatment, these anisotropies are detected as reflections: an intensity-based peak search places almost half of its detections inside the (100) radius, along the static spike directions (Bragg vector map, Fig. 2C). We remove the ZB contribution in two steps. The static part is removed by subtracting the average anisotropy of the dataset, scaled with the intensity of each pattern, $\tilde{C}$\textsubscript{i} = C\textsubscript{i} $-$ S\textsubscript{i} $\langle$C$\rangle$/$\langle$S$\rangle$; this also removes any orientation texture common to the whole field of view. The fluctuating part is predicted from the ZB core itself: $\tilde{C}$(r) of every radius was regressed (ridge regression) on the real and imaginary parts of $\tilde{C}$ and on S at r = 2--7 pixels, inside the ZB core and free of specimen reflections, and the prediction was subtracted from both harmonics before computing z and $\alpha$. Whatever remains and is not centrosymmetric raises $\alpha$ instead of producing detections. After this treatment the Bragg vector map of the harmonic detections is rotationally uniform, as expected for the isotropic in-plane orientation of the face-on crystallites, with only a few percent of the detections inside the (100) radius (Fig. 2D). Fluctuations that are centrosymmetric and not predicted by the core, such as a thickness-dependent inelastic tail, are not removed by either step; this is the part that the energy filter removes in hardware.

\subsection*{Generalized likelihood-ratio test}
\addcontentsline{toc}{subsection}{Generalized likelihood-ratio test}
The radial harmonics compare every ring with the broadest possible two-fold pattern, cos 2$\theta$ and sin 2$\theta$. A crystallite, however, produces two narrow arcs of known radius and approximately known width. For a signal of known shape and unknown amplitude in Gaussian noise, signal detection theory provides the generalized likelihood-ratio test (GLRT): the unknown parameters are replaced by their maximum-likelihood estimates, and the ratio of the likelihoods with and without the signal is the test statistic (Kay, 1998). It is the basis of matched filtering in radar and communications and of particle picking in cryogenic electron microscopy (Sigworth, 2004); to our knowledge it has not been used for orientation mapping by 4D-STEM. For every pattern \textit{i}, the band of the polar pattern, pooled over neighbors as for the harmonics, is modeled bin by bin (radius \textit{r}, azimuth $\theta$, combined index \textit{k}) as
\begin{equation}
y_{ik} = b_i(r) + \sum_l x_{il}\, \beta_{lk} + A_i\, T_k(\varphi) + \varepsilon_{ik}, \qquad \mathrm{Var}(\varepsilon_{ik}) = \alpha \sum_j g_{ij}^2\, \mu_{ik}
\tag{4}
\end{equation}
\noindent where \textit{b}\textsubscript{i}(\textit{r}) is a free isotropic profile, the \textit{x}\textsubscript{il} are ZB regressors of pattern \textit{i} (a constant, the counts of the ZB core and the scores of its eight leading principal components, all from the polar bins at r = 2--7 pixels), the $\beta$\textsubscript{lk} are their coefficients for bin \textit{k}, common to all patterns, and \textit{T}($\varphi$) is a Friedel-pair template at orientation $\varphi$: a radial Gaussian ($\sigma$\textsubscript{q} = 0.07 nm\textsuperscript{$-$1}) centered in the band times two Gaussian arcs ($\sigma$\textsubscript{$\theta$} = 12\textdegree{}) at $\varphi$ and $\varphi$ + 180\textdegree{}, made zero-mean along $\theta$ so that it is orthogonal to the isotropic profile (Fig. 3A). The template width matches the arcs of the real detections (Results). The noise is treated as Gaussian with variance $\alpha$ $\Sigma$\textit{g}\textsuperscript{2} $\mu$, where $\mu$ is the expected count (isotropic profile plus ZB model) and $\alpha$ is the noise factor of the radial harmonics in the same band; the weights are \textit{w} = 1/($\alpha$ $\Sigma$\textit{g}\textsuperscript{2} $\mu$). The counts themselves are Poisson-distributed, broadened by charge sharing, and many bins hold only a few counts. The Gaussian form with the same mean and variance is nevertheless adequate here, because the statistic below is a weighted sum over hundreds of bins and therefore close to Gaussian (central limit theorem); any remaining deviation affects only the null distribution, which is calibrated empirically in the control band. Without a crystallite (hypothesis H\textsubscript{0}) A = 0; with one (H\textsubscript{1}) A > 0 at an unknown $\varphi$. The isotropic profile (azimuthal mean) and the ZB coefficients (unweighted least squares over all patterns) are estimated first, under H\textsubscript{0}; maximizing the likelihood of the residual \textit{e} over A $\geq$ 0 then gives, for each orientation, the closed form

\begin{equation}
L_i(\varphi) = \frac{\left[\max\left(0, \sum_k w_k\, e_{ik}\, T_k(\varphi)\right)\right]^2}{\sum_k w_k\, T_k(\varphi)^2}, \qquad L_i = \max_\varphi L_i(\varphi)
\tag{5}
\end{equation}
Because the nuisance terms are fitted first and the template is not projected onto their complement, L\textsubscript{i} is a two-step (plug-in) approximation of twice the logarithm of the likelihood ratio, and its square root, the score, approximates the fitted pair amplitude in units of its standard error; it is a weighted matched filter of the residual. The approximation affects the sensitivity, not the false-alarm rate, which is calibrated empirically. The maximizing $\varphi$ gives the orientation on the 5\textdegree{} grid of the polar data, without interpolation (Fig. 3C). The numerator is a weighted cross-correlation of the residual with the template along $\theta$ (Fig. 3B) and is computed for all orientations at once by fast Fourier transforms, as in harmonic orientation matching (Ophus et al., 2022; You et al., 2026), so the GLRT costs little more than the harmonics. The two methods are closely related: with the template cos 2($\theta$ $-$ $\varphi$) and without the constraint A $\geq$ 0, the maximum of L\textsubscript{i}($\varphi$) over $\varphi$ is the squared noise-normalized modulus of C\textsuperscript{(2)}, i.e. z\textsuperscript{2} of the radial harmonics. A narrow pair of arcs, however, also contains four-, six- and higher-fold harmonics with consistent phases (Fig. 3E); the matched template collects them, the radial template selects the reflection within the band, and the constraint A $\geq$ 0 rejects anti-correlated noise. In return, the GLRT assumes an arc shape. To test how much this matters, we also evaluated a GLRT with free arc width, the maximum of L over templates with $\sigma$\textsubscript{$\theta$} = 8, 12, 20 and 30\textdegree{}. Pattern by pattern, the harmonic and GLRT scores are strongly correlated; about 14\% of the patterns of the filtered annealed scan exceed only the GLRT threshold, whereas a few percent exceed only the harmonic threshold. Because the maximum over correlated orientations of a constrained statistic has no simple null distribution, the threshold is taken from the control band (Fig. 3D), as for all methods (below).

\begin{figure}[tbp]
\centering
\includegraphics[width=\linewidth]{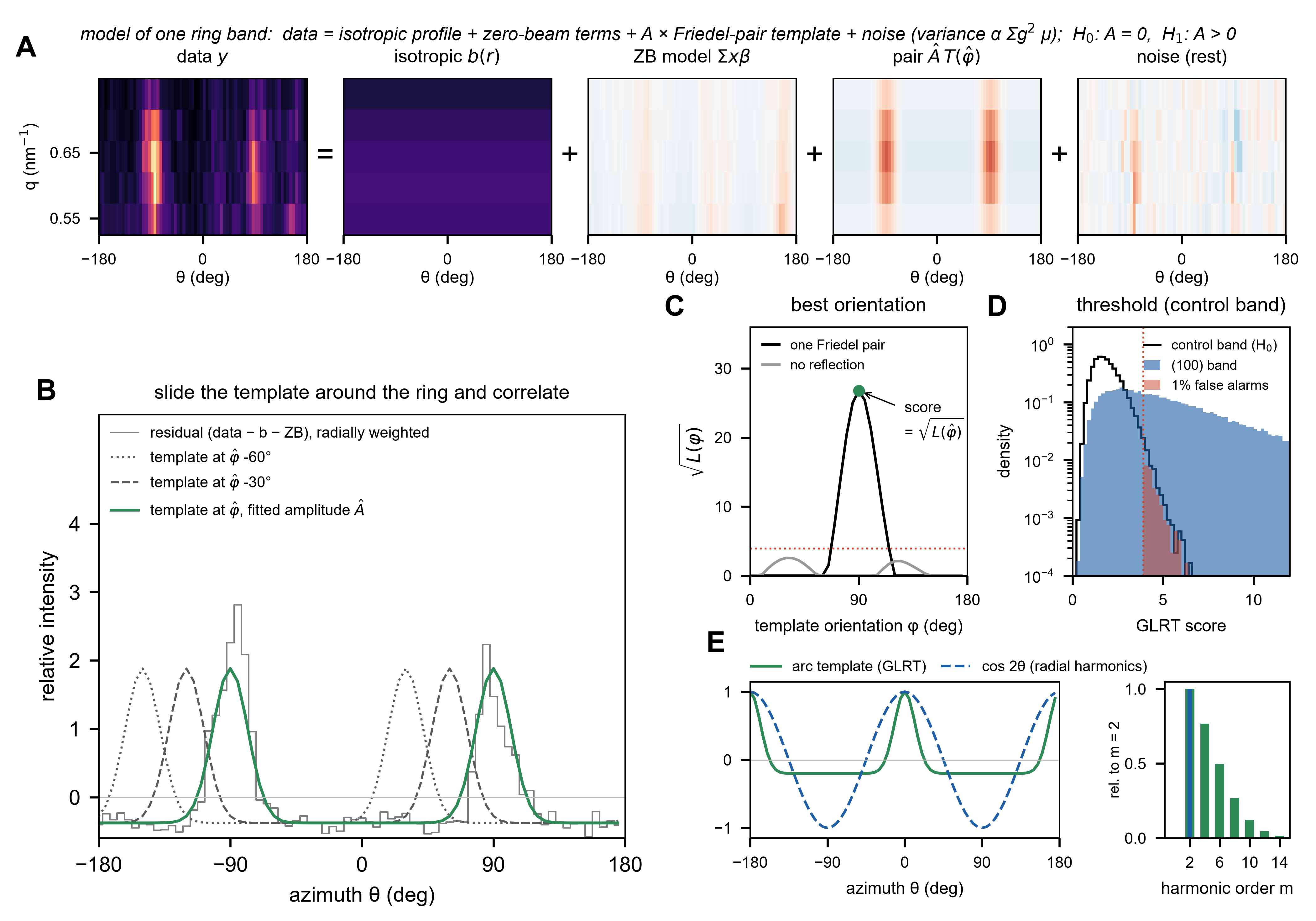}
\setcounter{figure}{2}
\caption{Principle of the generalized likelihood-ratio test (GLRT), shown for the (100) band of the single-pair pattern of Fig. 2A (filtered scan of annealed P3HT:PC\textsubscript{71}BM). (A) Decomposition of the model of equation (4): the polar band of the pattern (radius $\times$ azimuth) is the sum of a free isotropic profile \textit{b}(\textit{r}), the ZB model (fitted nuisance terms $\Sigma$\textit{x}$\beta$), the Friedel-pair template \textit{T} at the best orientation scaled by the fitted amplitude $\hat{A}$, and the remaining noise; H\textsubscript{0}: A = 0, H\textsubscript{1}: A > 0; magma: counts, red--blue: signed deviations. (B) Template matching: the residual after \textit{b} and the ZB model, weighted radially with the template, along the ring, with the template at three orientations; at the best one, $\hat{\varphi}$, it follows both arcs. (C) The score $\sqrt{L(\varphi)}$ of equation (5) versus the template orientation for this pattern and for the no-reflection pattern of Fig. 2A; the maximum gives the score and the orientation; dotted line: threshold. (D) Decision: distributions of the score in the reflection-free control band (1.45--1.60 nm\textsuperscript{$-$1}), where H\textsubscript{0} holds, and in the (100) band; the threshold is the 99th percentile of the control band (shaded: 1\% false alarms). (E) The arc template ($\sigma$\textsubscript{$\theta$} = 12\textdegree{}) and cos 2$\theta$, the template implicit in the radial harmonics; right, azimuthal harmonic content relative to the two-fold component: the arcs also contain four-, six- and eight-fold components.}
\label{fig:3}
\end{figure}
\textit{Two-pair test.} Two crystallites with different orientations in the probed column produce two maxima of L\textsubscript{i}($\varphi$). To detect them, the fitted contribution $\hat{A}$ T($\hat{\varphi}$) of the best pair is subtracted from \textit{e}, and equation (5) is evaluated again for orientations at least 30\textdegree{} (2.5 arc widths) away from $\hat{\varphi}$, much as further grains are found in orientation matching by removing the best match (You et al., 2026). A second pair is counted when its score exceeds the same threshold. The chance level of the test is the rate of second pairs among the first-pair detections in the control band, 0--1.7\% in the four scans. This sequential fit approximates the joint two-pair fit; a single arc broader than the template leaves residual shoulders that can pass as a second pair close to 30\textdegree{}, which we tested by injection (Results).

\subsection*{Reference methods and a common threshold rule}
\addcontentsline{toc}{subsection}{Reference methods and a common threshold rule}
Two established peak detection methods were applied to the same polar data, each in its original form and in a matched version with the same pooling and noise normalization as the harmonics. (i) vDF sectors, as in Wu et al. (2022): the band intensity in six Friedel-folded 30\textdegree{} sectors, as a fraction \textit{v} of the band total, pooled over neighbors ($\sigma$\textsubscript{xy} = 1 probe pitch). As published, \textit{v} is converted into a spatial z score by the median and the median absolute deviation (MAD) over the scan; the MAD then includes the variation caused by real crystallites, which inflates it in a band where many patterns diffract. In the matched version, \textit{v} is normalized by its counting noise, [$\alpha$ $\Sigma$\textit{g}\textsuperscript{2} \textit{v}\textsubscript{0}(1 $-$ \textit{v}\textsubscript{0})/\textit{N}]\textsuperscript{1/2}, with the scan-mean fraction \textit{v}\textsubscript{0} of the sector, the pooled band counts \textit{N} and the $\alpha$ of the band. The score is the largest sector z. (ii) Polar peaks, a re-implementation of the polar peak finding used in py4DSTEM (Savitzky et al., 2021; Tsarfati et al., 2025): the Friedel-folded polar pattern minus a static ZB reference (the scan-mean pattern scaled by the ZB-core counts), smoothed by 1 pixel $\times$ 10\textdegree{} and divided by its Poisson noise; the score is the height of the highest local maximum in the band. In its original form it works on single patterns; the matched version is also pooled over neighbors ($\sigma$\textsubscript{xy} = 1 probe pitch), with the noise scaled accordingly. It does not reproduce the full py4DSTEM pipeline (elliptical transform, background fit, peak refinement). The radial harmonics use equation (2), the GLRT equation (5). For every method and dataset, the threshold was set to the 99th percentile of the same score in the control band, i.e. a false-alarm rate of 1\%, and checked in control2. A real film carries weak oriented signal also in the control bands, which makes the thresholds conservative; the false-alarm rate in each band itself was estimated with an antisymmetric template (Results). Uncertainties of detection fractions are 95\% intervals from a block bootstrap: blocks of 10 $\times$ 10 patterns, larger than the crystallites, were resampled with replacement, and the threshold was re-estimated in every resample.

To compare the methods against a known truth, we injected identical Friedel pairs (the template above, random orientation) into the polar data of the annealed F and U scans, in 3 $\times$ 3 blocks of patterns on a grid with a pitch of 7 patterns (1190 blocks), with Poisson-distributed counts (without charge sharing, and centered exactly on the ZB center of each pattern, without the centering errors of real arcs; both slightly favor detection). The amplitude is given relative to the mean filtered isotropic intensity per pixel at q(100); at amplitude 1, one pair adds 35 counts per binned pattern, 12\% of the filtered (100)-band counts. The amplitudes span recoveries from near zero to most of the pairs for the best methods, and the arc width of the template lies within the measured widths of the real (100) arcs (Results). An injection counts as recovered when the block center exceeds the threshold of the injected data with an angle error of at most 15\textdegree{}; the rate in the uninjected data (real crystallites plus chance) was subtracted. Since many block centers already contain a real crystallite (59\% in the filtered scan, by the GLRT), we also report the recovery on the other, quiet blocks. To test template mismatch, pairs with arcs of $\sigma$\textsubscript{$\theta$} = 6--30\textdegree{} were injected at equal integrated counts. The same amplitudes were injected into F and U, i.e. the same signal on different backgrounds; real arcs, however, carry more counts in U data, because electrons that are Bragg-scattered and lose energy to a plasmon are deflected by only about 0.05 mrad more and stay largely within the arc. The injection therefore compares methods; the filter benefit is taken from the real data. Data were processed with Python (NumPy, SciPy, h5py, hdf5plugin, Matplotlib); the scripts are available with the data.

\section*{Results}
\addcontentsline{toc}{section}{Results}
\subsection*{Zero-loss filtering and film thickness}
\addcontentsline{toc}{subsection}{Zero-loss filtering and film thickness}
At identical illumination the filtered scans recorded about two thirds of the counts of the unfiltered scans (Fig. 1B; Table 1). Since both modes collect the electrons up to the detector edge, $-$ln of this fraction estimates the thickness in units of the inelastic mean free path, \textit{t}/$\lambda$\textsubscript{in} $\approx$ 0.41. With $\lambda$\textsubscript{in} $\approx$ 113 nm for polystyrene at 200 kV (Chou \& Libera, 2003), the films are about 45 nm thick. This estimate is uncertain by at least 20\%: electrons scattered beyond the detector edge and losses below 2.5 eV that pass the slit bias it low, and the denser blend, with a shorter mean free path than polystyrene, biases it high. In the centered mean patterns (Fig. 1C), the PC\textsubscript{71}BM and $\pi$--$\pi$ rings stand out of a much lower background after filtering. The removed electrons are not distributed uniformly in angle (Fig. 1D): 60\% of the unfiltered intensity at the (100) reflection is inelastic, and about 80\% between the reflections. In single patterns (Fig. 1B), lamellar arcs next to the ZB are visible after filtering but are buried in the inelastic tail without it.

Ordered P3HT domains of a few to a few tens of nanometers occupy a small part of the \textasciitilde{}45 nm column probed at each position, lamellae of different orientation can overlap in projection, and a (100) arc of a face-on crystallite carries only a few percent of the ring intensity, on a background that at the (100) reflection is dominated by the ZB tail. The filter removes the inelastic part of this background, but not the elastic tail of the ZB itself. The filtered scans of both films also show a static two-fold anisotropy of about 2\% at 0.6--1.5 nm\textsuperscript{$-$1}, several times that of the unfiltered scans and along nearly the same direction in all four scans (Fig. 2B); since it appears in different areas, it is instrumental (the anisotropic elastic tail of the ZB, no longer diluted by the isotropic inelastic background), not a texture of the film, and it is removed with the average anisotropy.

\subsection*{The filter benefit seen with an established method}
\addcontentsline{toc}{subsection}{The filter benefit seen with an established method}
Figure 4 shows vDF orientation maps of the annealed film at equal dose; the detection percentages of all reflections and methods are listed in Table 2 and the F/U differences in Table 3. For the strong (100) reflection, vDF detected about the same fraction of patterns with and without the filter (Fig. 4A, B). The benefit was clear for the weak (200) reflection, whose vDF detections doubled, and for the (100) reflection of the as-cast film (factor 2.0); for (300) they rose by a quarter (Fig. 4E). For $\pi$--$\pi$ stacking, MAD-normalized vDF detected fewer patterns in the filtered scan (Fig. 4C, D). This is an artifact of the normalization: in the filtered data, the oriented (010) signal is stronger relative to the counts, which inflates the MAD over the scan and raises the effective threshold. Normalized by the counting noise, the same sectors detected 58\% and 53\% of the patterns, filtered and unfiltered (Table 2).

\begin{figure}[tbp]
\centering
\includegraphics[width=\linewidth]{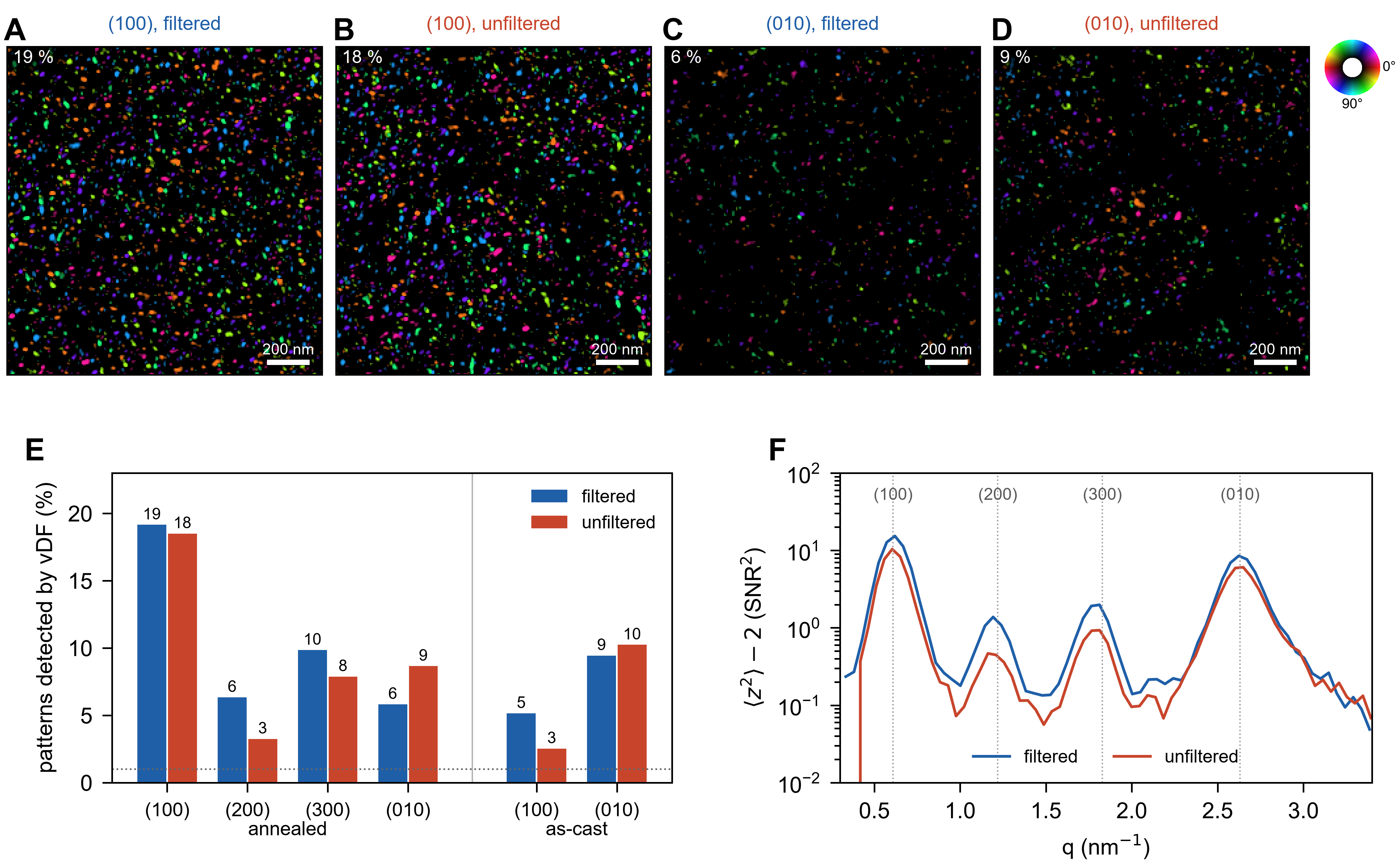}
\setcounter{figure}{3}
\caption{The filter benefit with the established vDF analysis, annealed P3HT:PC\textsubscript{71}BM at equal dose. (A--D) vDF orientation maps of the (100) and (010) bands, filtered and unfiltered, sector score normalized by the spatial median absolute deviation as published; hue: direction of the reciprocal lattice vector in the detector frame of Fig. 1B, mod 180\textdegree{} (color wheel, 0\textdegree{} along +x, 90\textdegree{} downwards); shown where the score exceeds the 1\%-false-alarm threshold, brightness rising to twice the threshold; percentage of detected patterns in each map. Scale bars 200 nm. (E) vDF detection percentage per reflection, annealed and as-cast films; dotted line: false-alarm rate. (F) Anisotropy spectra ($\langle$z\textsuperscript{2}$\rangle$ $-$ 2 per radial bin, radial harmonics) of the annealed scans; dotted lines: P3HT reflections.}
\label{fig:4}
\end{figure}
\begin{table}[tbp]
\centering
\setcounter{table}{1}
\caption{Detection of oriented reflections, filtered / unfiltered at equal dose: percentage of patterns above the 1\%-false-alarm threshold of each method (threshold from the control band 1.45--1.60 nm\textsuperscript{$-$1}; row 'threshold': threshold score). Row 'control2': percentage above the same threshold in a second reflection-free band, 0.85--1.00 nm\textsuperscript{$-$1} (nominal 1\%). vDF, MAD: sector score normalized by the spatial median absolute deviation, as published; vDF, noise: normalized by the counting noise; polar peaks, per pattern: a simplified re-implementation of the py4DSTEM polar peak finding; pooled: smoothed in real space like all other methods; GLRT, free width: maximum over arc widths of 8--30\textdegree{}. 95\% block-bootstrap intervals: $\pm$0.1 to $\pm$1.9 percentage points (Table S1). Annealed: P3HT\_TA10min / \_0001; as-cast: P3HT\_WO\_0002 / \_0003.}
\label{tab:2}
\footnotesize
\setlength{\tabcolsep}{3pt}
\begin{tabular}{@{}>{\RaggedRight\arraybackslash}p{\dimexpr 0.0971\linewidth-2\tabcolsep\relax}>{\RaggedRight\arraybackslash}p{\dimexpr 0.1082\linewidth-2\tabcolsep\relax}>{\RaggedRight\arraybackslash}p{\dimexpr 0.1102\linewidth-2\tabcolsep\relax}>{\RaggedRight\arraybackslash}p{\dimexpr 0.1102\linewidth-2\tabcolsep\relax}>{\RaggedRight\arraybackslash}p{\dimexpr 0.1102\linewidth-2\tabcolsep\relax}>{\RaggedRight\arraybackslash}p{\dimexpr 0.1102\linewidth-2\tabcolsep\relax}>{\RaggedRight\arraybackslash}p{\dimexpr 0.1336\linewidth-2\tabcolsep\relax}>{\RaggedRight\arraybackslash}p{\dimexpr 0.1102\linewidth-2\tabcolsep\relax}>{\RaggedRight\arraybackslash}p{\dimexpr 0.1102\linewidth-2\tabcolsep\relax}@{}}
\toprule
\textbf{Film} & \textbf{Band} & \textbf{vDF, MAD (\%)} & \textbf{vDF, noise (\%)} & \textbf{Polar peaks, per pattern (\%)} & \textbf{Polar peaks, pooled (\%)} & \textbf{Harmonics (\%)} & \textbf{GLRT (\%)} & \textbf{GLRT, free width (\%)} \\ \midrule
annealed & (100) & 19.2 / 18.5 & 47.3 / 46.1 & 19.9 / 8.0 & 32.8 / 8.3 & 47.0 / 44.2 & 59.1 / 54.5 & 59.0 / 54.4 \\
annealed & (200) & 6.3 / 3.2 & 9.1 / 4.6 & 2.5 / 1.3 & 2.5 / 1.2 & 7.6 / 4.0 & 13.0 / 5.8 & 13.9 / 5.8 \\
annealed & (300) & 9.8 / 7.9 & 16.3 / 11.4 & 5.0 / 2.0 & 7.9 / 1.8 & 11.5 / 7.3 & 22.5 / 14.6 & 24.9 / 15.7 \\
annealed & (010) & 5.8 / 8.7 & 57.7 / 52.8 & 11.3 / 4.2 & 19.0 / 2.8 & 56.0 / 51.1 & 67.7 / 60.3 & 72.8 / 64.1 \\
annealed & control2 & 0.9 / 1.2 & 0.9 / 1.6 & 0.2 / 0.8 & 0.0 / 0.7 & 1.2 / 1.6 & 1.0 / 1.2 & 1.1 / 1.1 \\
annealed & threshold & 3.32 / 3.12 & 3.52 / 3.16 & 1.49 / 1.78 & 2.09 / 3.66 & 3.43 / 3.21 & 3.91 / 3.57 & 4.16 / 3.83 \\
as-cast & (100) & 5.1 / 2.5 & 19.1 / 11.7 & 1.9 / 0.7 & 2.3 / 1.1 & 19.5 / 9.6 & 24.6 / 12.3 & 25.2 / 12.9 \\
as-cast & (200) & 1.2 / 1.0 & 1.6 / 1.2 & 0.6 / 1.0 & 0.2 / 0.9 & 1.3 / 1.2 & 1.6 / 1.1 & 1.7 / 1.2 \\
as-cast & (300) & 1.5 / 1.1 & 1.9 / 1.4 & 1.1 / 1.3 & 2.6 / 1.3 & 1.6 / 1.5 & 2.0 / 1.7 & 2.3 / 1.8 \\
as-cast & (010) & 9.4 / 10.2 & 55.3 / 43.7 & 4.1 / 1.5 & 13.5 / 1.3 & 47.6 / 37.5 & 65.5 / 52.5 & 71.5 / 58.5 \\
as-cast & control2 & 1.1 / 0.9 & 1.0 / 1.1 & 0.1 / 0.5 & 0.0 / 0.6 & 1.1 / 1.0 & 0.9 / 1.1 & 0.9 / 1.2 \\
as-cast & threshold & 3.16 / 3.09 & 3.17 / 3.01 & 1.53 / 1.87 & 2.04 / 3.85 & 3.17 / 3.06 & 3.68 / 3.41 & 3.94 / 3.63 \\
\bottomrule
\end{tabular}
\end{table}
\begin{table}[tbp]
\centering
\setcounter{table}{2}
\caption{Filter benefit per reflection. F $-$ U: difference of the detection percentages of Table 2 in percentage points, with 95\% block-bootstrap interval (sampling within the two areas only; the spread between areas is given in the text). $\eta$: effective dose factor of the radial harmonics, equation (3), with the ZB-core model; without it; and with the noise factor $\alpha$ of the control band instead of the band's own $\alpha$ (n.d., $\langle$z\textsuperscript{2}$\rangle$\textsubscript{U} $-$ 2 < 0.3). $\alpha$: noise factor of the band from the three-fold harmonic. Arc counts U/F: square root of the ratio of the mean squared oriented counts, ($\langle$z\textsuperscript{2}$\rangle$ $-$ 2) $\alpha$ S/2, unfiltered over filtered.}
\label{tab:3}
\footnotesize
\setlength{\tabcolsep}{3pt}
\begin{tabular}{@{}>{\RaggedRight\arraybackslash}p{\dimexpr 0.0971\linewidth-2\tabcolsep\relax}>{\RaggedRight\arraybackslash}p{\dimexpr 0.0805\linewidth-2\tabcolsep\relax}>{\RaggedRight\arraybackslash}p{\dimexpr 0.1691\linewidth-2\tabcolsep\relax}>{\RaggedRight\arraybackslash}p{\dimexpr 0.1691\linewidth-2\tabcolsep\relax}>{\RaggedRight\arraybackslash}p{\dimexpr 0.0725\linewidth-2\tabcolsep\relax}>{\RaggedRight\arraybackslash}p{\dimexpr 0.0966\linewidth-2\tabcolsep\relax}>{\RaggedRight\arraybackslash}p{\dimexpr 0.0977\linewidth-2\tabcolsep\relax}>{\RaggedRight\arraybackslash}p{\dimexpr 0.1208\linewidth-2\tabcolsep\relax}>{\RaggedRight\arraybackslash}p{\dimexpr 0.0966\linewidth-2\tabcolsep\relax}@{}}
\toprule
\textbf{Film} & \textbf{Band} & \textbf{Harmonics F $-$ U} & \textbf{GLRT F $-$ U} & \textbf{$\eta$} & \textbf{$\eta$, no ZB model} & \textbf{$\eta$, $\alpha$ of control} & \textbf{$\alpha$ F / U} & \textbf{Arc counts U/F} \\ \midrule
annealed & (100) & +2.8 (+0.9, +4.6) & +4.6 (+3.0, +6.5) & 1.23 & 2.67 & 1.95 & 3.19 / 2.02 & 1.20 \\
annealed & (200) & +3.6 (+2.9, +4.4) & +7.3 (+6.4, +8.4) & 2.30 & 2.72 & 2.20 & 1.78 / 1.75 & 1.55 \\
annealed & (300) & +4.2 (+3.3, +5.2) & +7.9 (+6.4, +9.3) & 1.94 & 1.98 & 1.87 & 1.81 / 1.78 & 1.24 \\
annealed & (010) & +5.0 (+2.9, +7.1) & +7.4 (+5.3, +9.7) & 1.35 & 1.35 & 1.36 & 1.96 / 1.90 & 1.19 \\
as-cast & (100) & +9.9 (+8.5, +11.1) & +12.3 (+10.9, +14.1) & 2.31 & 7.14 & 2.59 & 1.86 / 1.77 & 1.16 \\
as-cast & (200) & +0.1 (-0.2, +0.5) & +0.5 (+0.2, +0.8) & n.d. & n.d. & n.d. & 1.73 / 1.77 & -- \\
as-cast & (300) & +0.2 (-0.2, +0.6) & +0.4 (+0.0, +0.8) & n.d. & n.d. & n.d. & 1.82 / 1.78 & -- \\
as-cast & (010) & +10.1 (+7.3, +12.3) & +13.1 (+10.6, +15.4) & 1.48 & 1.47 & 1.58 & 1.93 / 1.87 & 1.26 \\
\bottomrule
\end{tabular}
\end{table}
The anisotropy spectra of the radial harmonics (Fig. 4F) give the same picture in calibrated units: filtering raised the oriented signal at every reflection, with effective dose factors of $\eta$ $\approx$ 1.2 for the annealed (100) reflection, about 2 for the weak (200) and (300) reflections and for the as-cast (100) reflection, and 1.3--1.5 for $\pi$--$\pi$ stacking (Table 3). As expected, the gain is larger at small scattering angles and for weak reflections. In detection fractions, the harmonics and the GLRT found 1.5--2.3 times more (200), (300) and as-cast (100) orientations with the filter, well outside the bootstrap intervals (Table 3). For the annealed (100) reflection, filtering raised the detections of the harmonics and the GLRT by only 3--5 percentage points. The bootstrap intervals cover sampling within one area only. Between areas of the annealed film, which has larger domains than the as-cast film, the variation is larger: the two further annealed F areas, recorded at the same dose as each other, gave 51 and 56\% (harmonics; Table S4), whereas the four filtered as-cast areas agreed within $\pm$0.7 points (standard deviation). Where most crystallites are already well above the threshold, a higher signal-to-noise ratio adds few detections, and a difference of a few points between one F and one U area of the annealed film is not significant. These numbers, however, use the three-fold noise reference, which in the filtered annealed (100) band also counts a three-fold artifact of the ZB as noise; with a reference free of it, the difference was 13--15 points, about 3 times the spread between the two further annealed areas with the same reference (see the checks at the end of the Results). Without the ZB-core model, $\eta$ of the as-cast (100) reflection would be 7.1, more than the inelastic share of the intensity allows (2.6, Discussion); the unmodeled ZB fluctuations bias the plain statistic of the unfiltered data.

\subsection*{Pushing detection to the limit on filtered data}
\addcontentsline{toc}{subsection}{Pushing detection to the limit on filtered data}
Figure 5 compares the methods on the same filtered scan of the annealed film. With the same 1\% false-alarm rule, the radial harmonics and the GLRT detected an oriented (100) reflection in about half or more of the patterns, MAD-normalized vDF and per-pattern polar peaks in about a fifth (Fig. 5E). Most of this difference comes from the normalization and pooling, not from the harmonic basis: normalized by the counting noise, the vDF sectors detected as many (100) and (010) orientations as the harmonics, 2.5--10 times more than with the MAD in the four scans (Table 2). Pooling raised the detections of polar peaks less, and their false-alarm rate in control2 stayed far below the nominal 1\% (0.01--0.8\%), whereas it was 0.9--1.6\% for all other methods (Table 2). The null distribution of a local maximum normalized by per-pixel Poisson noise depends on the count level, so a threshold set in one band does not hold in another. The GLRT detected 18--40\% more than the harmonics and 5--29\% more than the noise-normalized sectors ((100) and (010), four scans), and its free-width version mainly added (010) detections. Where two methods both detected a pattern, their orientations mostly agreed within 15\textdegree{}, so the additional detections extend the same domains rather than adding random orientations. The maps show the face-on domains of the annealed film as a dense mosaic of regions a few probe positions across (Fig. 5A--D); since the maps are pooled over neighbors, their resolution is about 17 nm (footprint and pooling combined), and smaller domains appear at this size.

\begin{figure}[tbp]
\centering
\includegraphics[width=\linewidth]{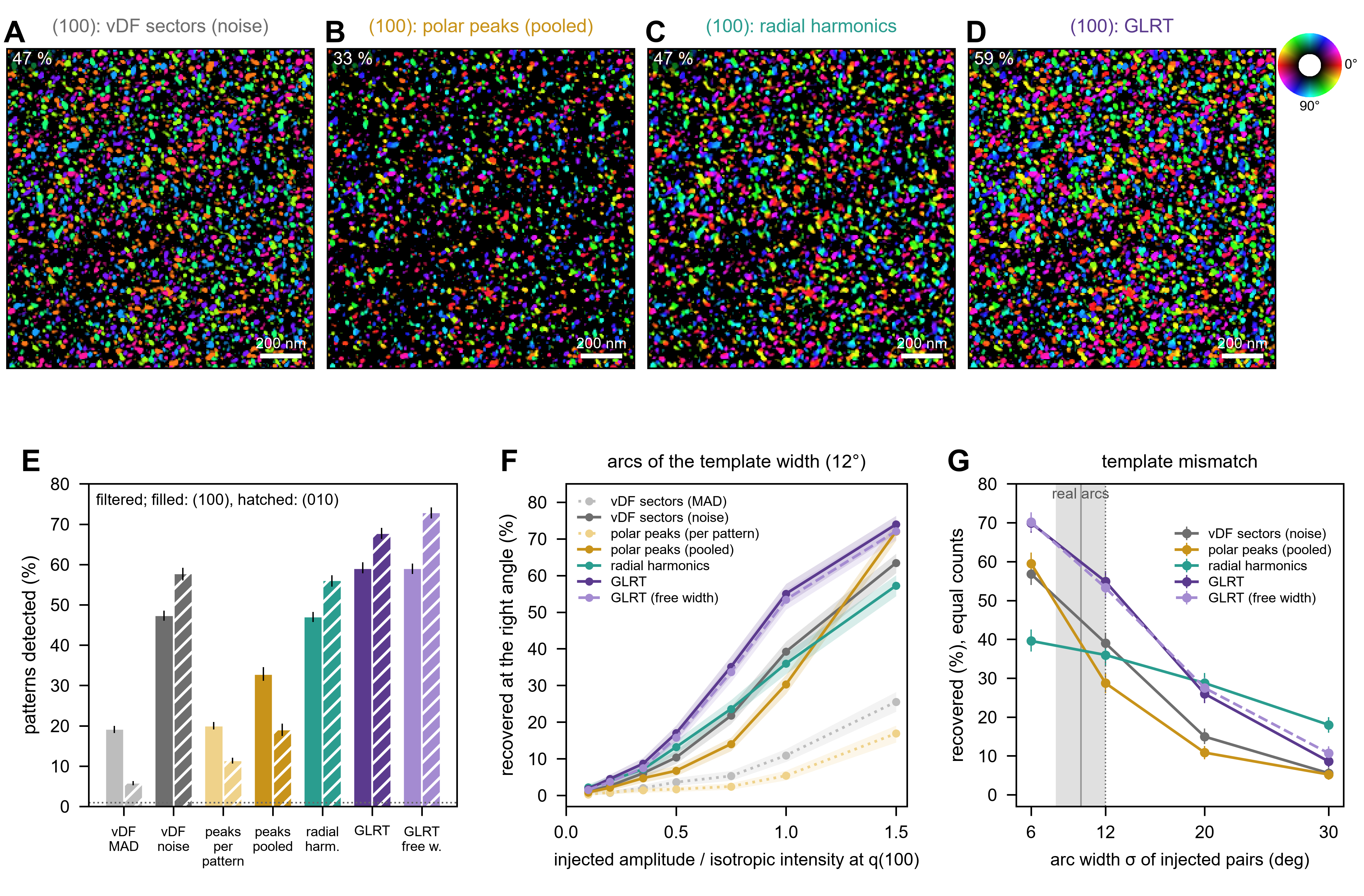}
\setcounter{figure}{4}
\caption{Peak detection methods on the filtered scan of annealed P3HT:PC\textsubscript{71}BM. (A--D) (100) orientation maps of the matched methods, all pooled over neighboring patterns ($\sigma$ = 1 probe pitch) and normalized by the counting noise: vDF sectors, polar peaks, radial harmonics and GLRT; same false-alarm rule and color coding as Fig. 4. (E) Percentage of detected patterns per method, (100) (filled) and (010) (hatched), filtered; light colors: vDF as published (normalized by the spatial MAD) and polar peaks per pattern (py4DSTEM-like); error bars: 95\% block-bootstrap intervals. (F) Injection benchmark: recovered fraction of injected (100) pairs of the template shape versus their amplitude; shaded: 95\% intervals. (G) Template mismatch: recovery at amplitude 1 of pairs whose arcs have the width $\sigma$\textsubscript{$\theta$}, at equal integrated counts; dotted line: width of the GLRT template; grey band and line: interquartile range and median of the arc widths of strong single-pair (100) detections in the same scan.}
\label{fig:5}
\end{figure}
The injection benchmark (Fig. 5F; Table 4) puts these rates on a common scale for arcs of the template shape. The GLRT recovered the most pairs, followed by the noise-normalized sectors and the harmonics, pooled polar peaks, MAD-normalized vDF and per-pattern polar peaks. To reach 20\% recovery, the GLRT needed a 1.3 and 1.2 times weaker signal than the noise-normalized sectors and the harmonics; since the signal-to-noise ratio grows with the square root of dose, this corresponds to 0.58 and 0.67 of the dose, and to about a sixth of the dose of MAD-normalized vDF. On quiet blocks, without a real crystallite at the block center, the GLRT recovered 92\% of the pairs at amplitude 1 (all blocks: 55\%; Table S2). This advantage depends on the arc width (Fig. 5G; Table S3). For arcs of 6--12\textdegree{}, the GLRT recovered the most pairs; at 20\textdegree{} it fell to the level of the harmonics, and at 30\textdegree{} below it (9\% versus 18\%), with the free-width GLRT in between. The harmonics were the least sensitive to the arc width. The arcs of the strong single-pair (100) detections in the real data had a median width of 10\textdegree{} (interquartile range 8--12\textdegree{}, 90\% below 14\textdegree{}; unfiltered 10\textdegree{}, as-cast 8\textdegree{}). These detections were selected by the GLRT, which favors narrow arcs; selected instead by the harmonics, which are the least sensitive to the arc width, they had a median width of 10\textdegree{}, with 90\% below 17\textdegree{}. For the lamellar arcs of these films the template therefore applies, and the GLRT is the most sensitive method.

\begin{table}[tbp]
\centering
\setcounter{table}{3}
\caption{Injection benchmark on the annealed pair: percentage of injected (100) Friedel pairs (arc width $\sigma$\textsubscript{$\theta$} = 12\textdegree{}) recovered at the right angle ($\pm$ 15\textdegree{}) minus the rate without injection, filtered / unfiltered, versus the injected amplitude (relative to the filtered isotropic intensity per pixel at q(100)). 95\% intervals over the blocks: Table S2. Amplitude for 20\% recovery (--, not reached) and the dose factor of the filter, $\eta$\textsubscript{inj} = (A\textsubscript{U}/A\textsubscript{F})\textsuperscript{2}, for equal injected counts and corrected for the higher arc counts of real crystallites in unfiltered data, (A\textsubscript{U}/(1.20 A\textsubscript{F}))\textsuperscript{2}.}
\label{tab:4}
\footnotesize
\setlength{\tabcolsep}{3pt}
\begin{tabular}{@{}>{\RaggedRight\arraybackslash}p{\dimexpr 0.1657\linewidth-2\tabcolsep\relax}>{\RaggedRight\arraybackslash}p{\dimexpr 0.1168\linewidth-2\tabcolsep\relax}>{\RaggedRight\arraybackslash}p{\dimexpr 0.1168\linewidth-2\tabcolsep\relax}>{\RaggedRight\arraybackslash}p{\dimexpr 0.1168\linewidth-2\tabcolsep\relax}>{\RaggedRight\arraybackslash}p{\dimexpr 0.1168\linewidth-2\tabcolsep\relax}>{\RaggedRight\arraybackslash}p{\dimexpr 0.1336\linewidth-2\tabcolsep\relax}>{\RaggedRight\arraybackslash}p{\dimexpr 0.1168\linewidth-2\tabcolsep\relax}>{\RaggedRight\arraybackslash}p{\dimexpr 0.1168\linewidth-2\tabcolsep\relax}@{}}
\toprule
\textbf{Amplitude} & \textbf{vDF, MAD} & \textbf{vDF, noise} & \textbf{Polar peaks, per pattern} & \textbf{Polar peaks, pooled} & \textbf{Harmonics} & \textbf{GLRT} & \textbf{GLRT, free width} \\ \midrule
0.1 & 0.5 / 0.2 & 1.1 / 1.0 & 0.3 / 0.1 & 0.8 / 0.0 & 2.2 / 0.9 & 1.8 / 1.2 & 1.5 / 1.2 \\
0.2 & 0.8 / 0.6 & 2.6 / 3.4 & 0.8 / 0.3 & 2.1 / 0.5 & 4.0 / 2.8 & 4.5 / 3.9 & 3.7 / 3.2 \\
0.35 & 2.0 / 1.3 & 6.1 / 6.1 & 1.4 / 0.5 & 4.7 / 1.5 & 7.1 / 5.8 & 8.7 / 8.3 & 7.5 / 7.7 \\
0.5 & 3.6 / 2.4 & 10.3 / 10.3 & 1.7 / 1.3 & 6.7 / 2.1 & 13.2 / 9.5 & 17.0 / 13.6 & 15.8 / 12.9 \\
0.75 & 5.3 / 4.9 & 21.8 / 20.1 & 2.4 / 1.9 & 14.0 / 4.0 & 23.6 / 18.2 & 35.1 / 28.8 & 33.7 / 27.7 \\
1 & 10.9 / 7.3 & 39.2 / 31.6 & 5.4 / 3.1 & 30.3 / 6.7 & 36.0 / 27.6 & 55.0 / 47.5 & 53.4 / 45.5 \\
1.5 & 25.5 / 21.0 & 63.4 / 57.6 & 16.9 / 6.0 & 72.0 / 17.3 & 57.2 / 47.1 & 73.9 / 72.1 & 72.1 / 69.9 \\
amplitude for 20\% & 1.31 / 1.46 & 0.71 / 0.75 & -- / -- & 0.84 / -- & 0.66 / 0.80 & 0.54 / 0.60 & 0.56 / 0.62 \\
$\eta$\textsubscript{inj}, equal counts & 1.25 & 1.11 & -- & -- & 1.45 & 1.25 & 1.23 \\
$\eta$\textsubscript{inj}, U arcs $\times$ 1.20 & 0.86 & 0.76 & -- & -- & 1.00 & 0.86 & 0.85 \\
\bottomrule
\end{tabular}
\end{table}
At equal injected counts, the filtered data gave higher recoveries than the unfiltered data (Table 4). This comparison, however, overstates the filter gain, because the arcs of real crystallites carry more counts without the filter: from the oriented signal of the real data, the (100) arcs of the unfiltered scan carry 1.2 times the counts of those of the filtered scan (Table 3). Corrected for this ratio, the injection gives $\eta$\textsubscript{inj} $\approx$ 0.8--1.0 for the noise-normalized methods, i.e. no significant filter gain for the strong annealed (100) reflection, in line with the small real-data difference with the same three-fold noise reference.

\subsection*{A more challenging sample: as-cast P3HT:PC\textsubscript{71}BM}
\addcontentsline{toc}{subsection}{A more challenging sample: as-cast P3HT:PC\textsubscript{71}BM}
In the as-cast film the face-on domains are small and rare (Kraus et al., 2026). Here filtering about doubled the (100) detections of every noise-normalized method (Fig. 6A--E; Table 3), and the combination of filtering and the GLRT detected about 10 times more (100) orientations than unfiltered data evaluated with vDF as published. Filtering also raised the $\pi$--$\pi$ detections of the noise-normalized methods. The result is reproducible across areas (Fig. 6F; Table S4): the four filtered areas gave 20.0 $\pm$ 0.7\% (harmonics) and 25.5 $\pm$ 0.7\% (GLRT), the two unfiltered areas 9.6--10.1\% and 12.3--13.1\%, and the last filtered area, recorded after the unfiltered ones, shows that the instrument state did not drift.

\begin{figure}[tbp]
\centering
\includegraphics[width=\linewidth]{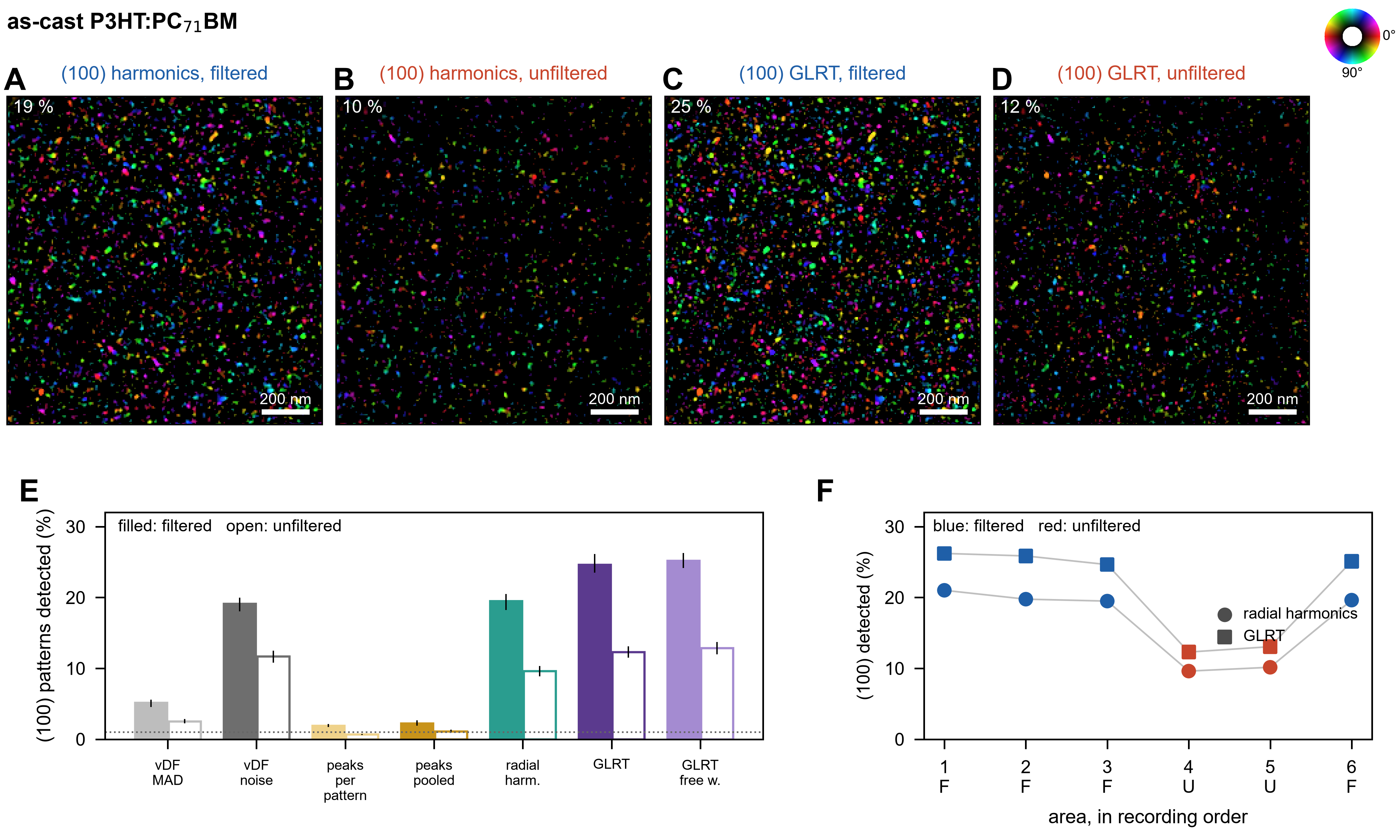}
\setcounter{figure}{5}
\caption{As-cast P3HT:PC\textsubscript{71}BM. (A--D) (100) orientation maps of the radial harmonics and the GLRT, filtered and unfiltered at equal dose; color coding as in Fig. 4; scale bars 200 nm. (E) (100) detection percentages of all methods, filtered (filled) and unfiltered (open), with 95\% block-bootstrap intervals. (F) Reproducibility: (100) detection percentage of the radial harmonics and the GLRT in the six as-cast areas, in recording order, each with the control-band threshold of its own scan; filtered (blue) and unfiltered (red).}
\label{fig:6}
\end{figure}
\subsection*{Overlapping crystallites}
\addcontentsline{toc}{subsection}{Overlapping crystallites}
All single-pair methods report one orientation per pattern. The two-pair GLRT tests how often a second (100) pair at a different azimuth is present (Fig. 7). In the annealed film, about 20\% of the GLRT detections carried a significant second pair, in filtered and unfiltered data alike, against a chance level of 0--1.7\% in the control band; in the as-cast film, with its smaller and rarer domains, about 4--6\% (Fig. 7C). Two controls show that most of these second pairs are real. First, single pairs injected at the (100) radius produced few false second pairs when their arcs were as narrow as the measured ones (4\% and 0\% for $\sigma$\textsubscript{$\theta$} = 8\textdegree{} and 12\textdegree{}), but 10\% and 18\% for 20\textdegree{} and 30\textdegree{}, and these piled up at 30--40\textdegree{} from the injected pair. The measured separations, in contrast, rise from 30\textdegree{} to a broad plateau at 50--70\textdegree{} (Fig. 7D). Second, the rate of second pairs rose from 14\% in the weakest quartile of the first-pair score to 20--21\% and then stayed constant over the other three quartiles, across which the first-pair score varied about 8-fold; the residuals of a misfit first pair would keep growing with its strength. The two-pair patterns are scattered over the whole scan (Fig. 7B). For these patterns the two-fold harmonic reports a single direction between the two pairs (Fig. 7A), within about 10\textdegree{} of their bisector (median), and about a quarter of them stay below its threshold because the two contributions partly cancel. A second pair can come from crystallites stacked along the beam or from neighboring crystallites within the footprint and the pooling radius, i.e. within about 17 nm; the present data do not distinguish the two.

\begin{figure}[tbp]
\centering
\includegraphics[width=\linewidth]{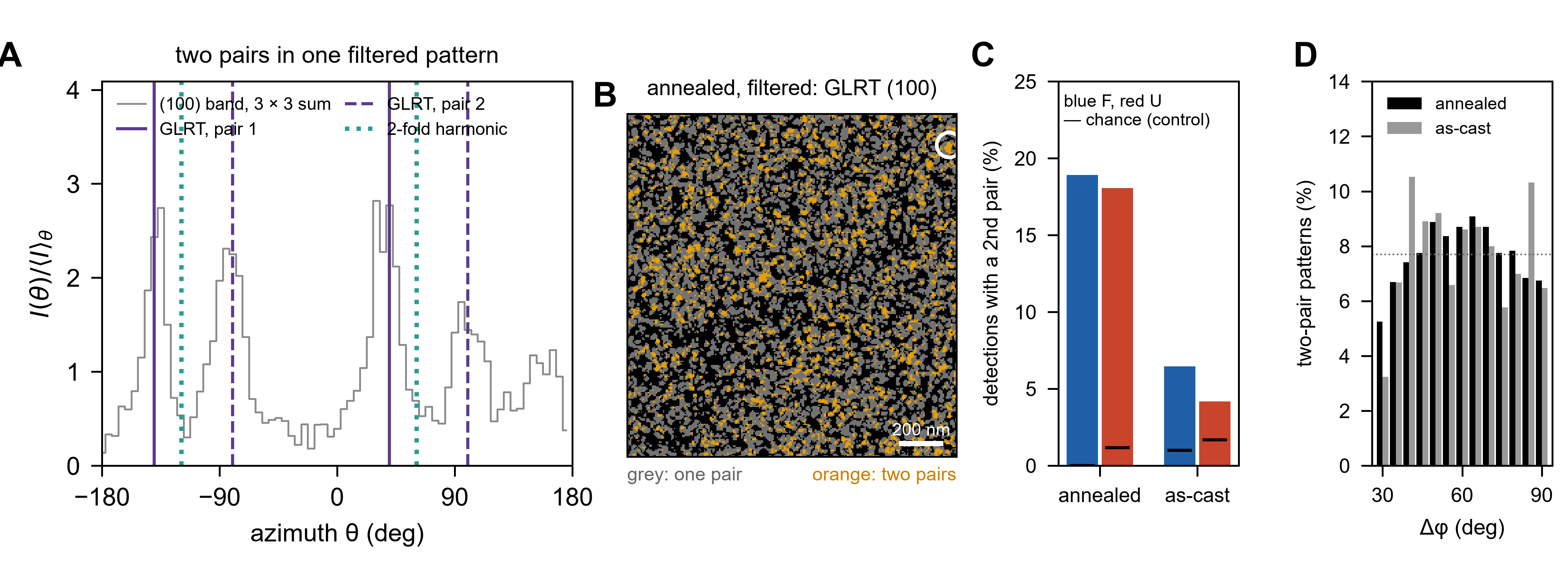}
\setcounter{figure}{6}
\caption{Overlapping crystallites. (A) A filtered pattern of the annealed film with two (100) Friedel pairs (3 $\times$ 3 sum, (100)-band intensity versus azimuth): orientations of the two pairs found by the two-pair GLRT (solid and dashed) and the single direction reported by the two-fold harmonic (dotted), which lies between them. (B) Filtered annealed scan: (100) GLRT detections with one pair (grey) and with a significant second pair (orange); circle: pattern of (A); scale bar 200 nm. (C) Fraction of the (100) GLRT detections with a second pair, annealed and as-cast, filtered (blue) and unfiltered (red); black bars: chance level in the control band (0--1.7\%). (D) Angular separation of the two pairs, filtered scans, counted per 5\textdegree{} step of the orientation grid (90\textdegree{} counted twice, because it is reached from one side only); dotted line: uniform distribution.}
\label{fig:7}
\end{figure}
\subsection*{Checks of the noise reference, the control bands and the (010) band}
\addcontentsline{toc}{subsection}{Checks of the noise reference, the control bands and the (010) band}
The noise factor of the filtered annealed (100) band, $\alpha$ = 3.2, is much higher than that of the unfiltered scan (2.0) and of all other bands and scans (1.7--2.0; Table 3). With the five- and seven-fold harmonics, which also carry no centrosymmetric signal, the same band gave $\alpha$ $\approx$ 1.9, as everywhere else (Fig. S2A; Table S8), so the excess is confined to the three-fold harmonic. It is not leakage of the arcs: it was even larger in patterns without any detection within two probe pitches ($\alpha$ = 4.6), and in the detected patterns the components of C\textsuperscript{(3)} parallel and perpendicular to the axis exp(3i$\hat{\varphi}$) of the detected pair were nearly equal ($\alpha$ = 3.4 and 3.2), whereas an unequal pair adds only to the parallel one. With the noise factor of the five- and seven-fold harmonics instead, the harmonics detected 60\% and 46\% of the filtered and unfiltered (100) patterns of the annealed pair, the GLRT 71\% and 56\% (differences +13 and +15 percentage points), $\eta$ was 2.0, and the two further filtered areas gave 62 and 66\% (harmonics; Table S8).

The control bands are not free of oriented signal. In the mean of the filtered annealed patterns aligned on a strong single (100) pair, the oriented intensity along the lamellar direction extends from (100) through (200) and (300), and its radial tails reach into both control bands (Fig. S2B, D); a (101) reflection near 1.42 nm\textsuperscript{$-$1} was not observed. Such signal raises the 99th percentile of the control band and thus the thresholds. To estimate the false-alarm rate in each band itself, we applied a GLRT with an antisymmetric template, arc($\varphi$) $-$ arc($\varphi$ + 180\textdegree{}) without its one-fold component, which is orthogonal to every centrosymmetric signal and has the same noise model, weights and orientation search as the pair GLRT; for pure Poisson noise, it exceeded the 99th percentile of the pair GLRT in 0.6--1.0\% of the patterns. In the data, it exceeded the control-band threshold in 0.2--0.8\% of the patterns in the (200), (300), (010) and control bands of all scans and in the as-cast (100) band, and in 1.1--1.2\% in the annealed (100) band, where the three-fold component enters it (Table S9). The 1\% rule is therefore conservative in most bands and close to nominal at (100).

The (010) band also contains the backbone reflections of face-on crystallites. In the (100)-aligned mean, (002) and ($\pm$102) appear as weak arcs 65--115\textdegree{} from (100) in the low-q half of the band, with about 3\% of the oriented intensity of a strong $\pi$--$\pi$ arc (Fig. S2B--D). Accordingly, the (100) and (010)-band detections of the same pattern were oriented 65--90\textdegree{} to each other beyond chance in only about 3\% of the (010)-band detections (Fig. S2E). The detections in this band, and the internal calibration on the maximum of its anisotropy, are thus dominated by $\pi$--$\pi$ stacking.

\section*{Discussion}
\addcontentsline{toc}{section}{Discussion}
The filter helps some reflections and methods much more than others. The detection statistic of a calibrated method is the oriented signal divided by the square root of $\alpha$ times the Poisson variance of all counts under it, and the filter acts on three terms. First, it lowers the Poisson variance. It also removes the part of the arc signal carried by electrons that were Bragg-scattered and lost energy, which in unfiltered data stays largely in the arc (1.2 times the filtered arc counts at the annealed (100) reflection). Relative to the mean intensity, a filtered pattern therefore looks noisier, because it contains fewer counts (in the (100) band about 35\% of the unfiltered counts here, Fig. 2A), while its absolute noise, which decides detection, is lower. The gain is bounded by the inelastic share of the intensity: integrated over the (100) band, the unfiltered data contain 2.8 times the filtered counts, and at the peak of the reflection 2.6 times (2.1 at the (010) reflection); the loss of arc signal reduces it further. Second, the filter can lower the excess noise $\alpha$ where the inelastic tail fluctuates from pattern to pattern; in the annealed film this was not the case, and $\alpha$ in the (100) band was higher in the filtered than in the unfiltered data (Table 3). This excess is confined to the three-fold harmonic and is not leakage of the arcs (Results). We attribute it to the three-fold part of the star of spikes around the ZB, which fluctuates from pattern to pattern, is not fully predicted from the ZB core and is no longer diluted by the inelastic background after filtering. Whether this residual also adds noise to the even harmonics cannot be measured, because these carry the signal. The three-fold reference treats it as noise and makes the threshold of the filtered annealed (100) band conservative; with the five- and seven-fold harmonics as reference, the filter added 13--15 percentage points at this reflection and $\eta$ was 2.0, close to the value with $\alpha$ of the control band (2.0; Table 3). The filter gain at the strong annealed (100) reflection thus lies between the variation between areas and about twice the dose. Third, an anisotropic inelastic tail can produce oriented low-angle signal that is not a reflection, i.e. a bias rather than noise; without the ZB-core model, $\eta$ of the as-cast (100) reflection exceeded the bound above. At equal dose the gain is largest where the signal is weakest relative to the inelastic background: higher-order and as-cast lamellar reflections, and low angles in general. For $\pi$--$\pi$ stacking at high angle the inelastic background is smaller and broader, and the gain was smaller. Finally, charge sharing costs dose as well: since each electron gives on average 1.51 counts but the variance of the counts is $\alpha$ $\approx$ 1.7--2.0 times their mean, the signal-to-noise ratio corresponds to a dose lower by $\alpha$/1.51 $\approx$ 1.2 than for counting single electrons, comparable to the filter gain at strong reflections, which event-based counting could recover.

The comparison of methods shows that the decisive step is the normalization. Normalized by the measured counting noise and pooled over neighboring patterns, coarse vDF sectors detected as many orientations as the radial harmonics, several times more than with a spatial MAD, which treats the signal of real crystallites as noise. The harmonics add a continuous orientation, the self-calibrated noise factor and the ZB treatment, which removes both the static and the predictable fluctuating anisotropy of the ZB. Peak finding on per-pixel Poisson-normalized maxima, in contrast, did not transfer its threshold between bands, which makes a common false-alarm rule impossible. The GLRT uses the same noise factor and ZB nuisance terms, collects the higher even harmonics of narrow arcs with its matched template, and was the most sensitive method for arcs as narrow as the measured ones; for broad arcs, as expected from bent lamellae or mosaic crystallites, the harmonics are the more robust choice, and a GLRT with free width recovers only part of the loss. Both methods assume one Friedel pair per pattern. Overlapping crystallites were present in a fifth of the detected patterns of the annealed film and are summed by the two-fold harmonic into one vector that points between them, or cancel. The two-pair GLRT recovers both orientations, and the four- and six-fold harmonics can identify such patterns, so a practical scheme is to map with the harmonics or the one-pair GLRT and to re-examine the detected patterns with the two-pair model.

Machine-learning peak detection methods were not included in the main comparison; the trained network of Marchese et al. (2026) was not yet publicly available. Two self-supervised denoising pipelines were tested on the same benchmark (Supplementary Note S1). A re-implementation of the pipeline of Kamijo et al. (2026), developed for cryogenic polystyrene recorded with a counting detector at about two orders of magnitude more electrons per pattern and a beam stopper, recovered more weak injected pairs than the radial harmonics, but its false-alarm rate in a reflection-free band stayed above the nominal 1\% (2--18\%), because the high-pass filter and the logarithm make the noise depend on the count level. The blind-patch denoiser of Khaykelson et al. (2026), developed for dose-limited nanobeam diffraction with a hybrid-pixel detector and run with the published code, made strong arcs clearer, but recovered fewer weak pairs than its own input and than the GLRT, also at matched detection fraction: close to the ZB, the patch that has to be hidden because of charge sharing covers most of an arc, and at a few counts per pixel the network pulls weak features toward the background. A false-alarm rate calibrated and checked in a second reflection-free band, as here, would allow such methods to be compared on equal terms.

Detection fractions from 4D-SCED maps must not be equated with crystalline volume fractions. The lamellar and $\pi$--$\pi$ order of these films fades at doses of a few to about 15 e\textsuperscript{$-$} \AA{}\textsuperscript{$-$2} (Wu et al., 2023; Kraus et al., 2026), and the oversampled scans accumulate a substantial fraction of this dose, so the reflections weaken already during the exposure that records them; the square-root conversion of signal amplitudes into dose factors assumes that they do not. Only crystallites whose lattice planes lie nearly parallel to the beam diffract into the recorded reflections, and small or thin domains stay below the threshold of any method. The detected fraction is therefore a lower bound on the ordered fraction at the given dose, filter setting and detection rule. Detection fractions should be compared only at equal dose, as are all filtered-versus-unfiltered comparisons in this work, and with the same filter setting and method; differences between single areas of a few percentage points need replicas. A full picture of the blend, including crystallites in orientations that do not diffract in a single projection and the crystal structure of the phases, needs complementary methods; for this reason we combine 4D-SCED correlatively with three-dimensional electron diffraction on the same specimens (Kraus et al., 2026).

For NFA blends, the decisive question is whether two closely spaced lamellar reflections can be told apart. In PM6:L8-BO, the donor and acceptor reflections lie only about 0.13 nm\textsuperscript{$-$1} apart, within the ZB tail, and in PM6:Y6 they are so close that they appear as one peak with a shoulder (Steinberger et al., 2026). A band sum cannot separate reflections that overlap radially: in 4D-SCED the radial width of a reflection is set by the size of the ZB spot (full width at half maximum 0.18 nm\textsuperscript{$-$1} here) and by the finite size of the crystallites. A larger convergence angle at the same defocus narrows the spot only by enlarging the probe footprint, i.e. at the cost of spatial resolution. A GLRT with one template per component at its own radius, taken from neat films, could assign detections to donor or acceptor, but it remains to be shown on NFA blends: cross-talk is expected when the radial separation is smaller than the ZB width, and blending can shift the spacings relative to the neat films. Our results identify what such a map needs: zero-loss filtering, which removes most of the background at these angles and keeps the low-angle signal free of inelastic artifacts; peak detection methods normalized by a measured noise level, with a model of the ZB and a false-alarm rate checked away from the calibration band; a test for overlapping crystallites; and radial templates of the components. Finally, the pair template and the three-fold noise reference assume centrosymmetric diffraction. In our films this holds: a search for single arcs that does not assume pairs found the Friedel mate of all but three of about 16 000 strong arcs, and the intensity ratio of the two arcs of a strong pair scattered around 1 nearly as narrowly as expected from counting noise alone, leaving an rms asymmetry of at most 8\% (Table S7). Thick or strongly tilted crystallites would break this symmetry, and $\alpha$ would then become conservative.

\section*{Conclusions}
\addcontentsline{toc}{section}{Conclusions}
A fast hybrid-pixel detector at the exit of a post-column imaging energy filter makes zero-loss filtered 4D-SCED possible at the speed and dose of conventional acquisition. In P3HT:PC\textsubscript{71}BM films about 45 nm thick, the 5 eV slit removed a third of the electrons and most of the intensity under the (100) reflection, and it raised the detections of weak lamellar reflections and of the sparse as-cast (100) reflection by a factor of 1.5--2.3; for strong reflections the gain lay between the variation between areas and about twice the dose, depending on whether a three-fold artifact of the zero beam is counted as noise. For detection, normalizing each pattern by the measured counting noise, with a three-fold harmonic as noise reference, a model of the zero beam and one false-alarm rule, mattered more than the choice of basis; a likelihood-ratio test with an arc template matched to the measured arc width added a fifth to two fifths more detections, and its two-pair extension found a second crystallite within about 17 nm, along the beam or side by side, in a fifth of the detected patterns of the annealed film. Because beam damage limits what can be seen, detection fractions are lower bounds and must be compared at equal dose. Energy filtering and noise-normalized statistics are thus a basis for mapping donor and acceptor domains in non-fullerene blends.

\section*{Acknowledgments}
\addcontentsline{toc}{section}{Acknowledgments}
The authors acknowledge funding from Deutsche Forschungsgemeinschaft (DFG, German Research Foundation) through the Research Training Group GRK 3103 (CorMic, project number 537140136) for supporting the work, and the instrumentation established via funding from DFG large instrument funds (project number 437645348 and 536748771), and the European Research Council (ERC) under the Horizon Europe research and innovation program (grant agreement No. 101164581, project HyperScaleEM). During this work, the authors used the AI coding assistants Claude Code (Anthropic) and Codex (OpenAI) to write and test analysis code, to run and track computations, to prepare figures and to edit the manuscript text. The authors checked all code, results and text and take full responsibility for the content of this article.

\section*{Author Contributions}
\addcontentsline{toc}{section}{Author Contributions}
M.W.: Conceptualization, Investigation, Formal analysis, Writing -- original draft. I.K.: Investigation, Resources (specimens). K.D.: Resources (specimen preparation), Investigation (dose series). P.P.: Investigation, Formal analysis, Resources, Methodology, Writing -- review \& editing. E.S.: Supervision, Funding acquisition, Writing -- review \& editing.

\section*{Data and Code Availability}
\addcontentsline{toc}{section}{Data and Code Availability}
The raw 4D-SCED data of the filtered and unfiltered scans of the annealed and as-cast P3HT:PC\textsubscript{71}BM films (Table 1) and the analysis scripts that produce all figures and tables are available at \url{https://doi.org/10.5281/zenodo.25399416}. The detection methods are implemented in the open-source package scatterem (module scatterem.reconstruction.crystallography.friedel\_pairs, Apache-2.0), version 0.7.0, archived at \url{https://doi.org/10.5281/zenodo.25386252}; three notebooks in its gallery reproduce the detection results of this paper from the deposited scans.

\FloatBarrier
\section*{Competing Interests}
\addcontentsline{toc}{section}{Competing Interests}
The authors declare none.

\noindent ORCID: M.W. \href{https://orcid.org/0000-0003-2113-0245}{0000-0003-2113-0245}; I.K. \href{https://orcid.org/0009-0001-7515-8676}{0009-0001-7515-8676}; K.D. \href{https://orcid.org/0009-0006-2717-1282}{0009-0006-2717-1282}; P.P. \href{https://orcid.org/0000-0002-8009-4515}{0000-0002-8009-4515}; E.S. \href{https://orcid.org/0000-0002-2723-5227}{0000-0002-2723-5227}

\section*{References}
\addcontentsline{toc}{section}{References}
\begin{refs}
\item Balhorn, L., MacPherson, Q., Bustillo, K.C., Takacs, C.J., Spakowitz, A.J. \& Salleo, A. (2022). Closing the loop between microstructure and charge transport in conjugated polymers by combining microscopy and simulation. \textit{Proc Natl Acad Sci USA} 119, e2204346119. \url{https://doi.org/10.1073/pnas.2204346119}
\item Beyer, A., Krause, F.F., Robert, H.L., Firoozabadi, S., Grieb, T., K\"ukelhan, P., Heimes, D., Schowalter, M., M\"uller-Caspary, K., Rosenauer, A. \& Volz, K. (2020). Influence of plasmon excitations on atomic-resolution quantitative 4D scanning transmission electron microscopy. \textit{Sci Rep} 10, 17890. \url{https://doi.org/10.1038/s41598-020-74434-w}
\item Bustillo, K.C., Zeltmann, S.E., Chen, M., Donohue, J., Ciston, J., Ophus, C. \& Minor, A.M. (2021). 4D-STEM of beam-sensitive materials. \textit{Acc Chem Res} 54, 2543--2551. \url{https://doi.org/10.1021/acs.accounts.1c00073}
\item Chaney, T.P., Levin, A.J., Schneider, S.A. \& Toney, M.F. (2022). Scattering techniques for mixed donor--acceptor characterization in organic photovoltaics. \textit{Mater Horiz} 9, 43--60. \url{https://doi.org/10.1039/d1mh01219c}
\item Chen, C., Wang, L., Xia, W., Qiu, K., Guo, C., Gan, Z., Zhou, J., Sun, Y., Liu, D., Li, W. \& Wang, T. (2024). Molecular interaction induced dual fibrils towards organic solar cells with certified efficiency over 20\%. \textit{Nat Commun} 15, 6865. \url{https://doi.org/10.1038/s41467-024-51359-w}
\item Chou, T.M. \& Libera, M. (2003). Mean free paths for inelastic electron scattering in silicon and poly(styrene) nanospheres. \textit{Ultramicroscopy} 94, 31--35. \url{https://doi.org/10.1016/S0304-3991(02)00192-4}
\item DECTRIS (2024). \textit{Application Note: Event Multiplicity}, version 1.8.1. Baden-Daettwil, Switzerland: DECTRIS Ltd.
\item DeLongchamp, D.M. (2025). Resonant soft X-ray scattering for organic photovoltaics. \textit{J Phys Chem B} 129, 3529--3545. \url{https://doi.org/10.1021/acs.jpcb.5c00362}
\item Egerton, R.F. (2011). \textit{Electron Energy-Loss Spectroscopy in the Electron Microscope}, 3rd ed. New York: Springer. \url{https://doi.org/10.1007/978-1-4419-9583-4}
\item Fatermans, J., Van Aert, S. \& den Dekker, A.J. (2019). The maximum a posteriori probability rule for atom column detection from HAADF STEM images. \textit{Ultramicroscopy} 201, 81--91. \url{https://doi.org/10.1016/j.ultramic.2019.02.003}
\item Goodman, J.W. (2015). \textit{Statistical Optics}, 2nd ed. Hoboken, NJ: Wiley.
\item Houben, L., Eyal, Z. \& Gur, D. (2025). The detection efficiency of low-dose cryo-4D STEM for biogenic crystals in frozen-hydrated samples. \textit{Faraday Discuss} 261, 269--285. \url{https://doi.org/10.1039/d5fd00027k}
\item Kahl, F., Gerheim, V., Linck, M., M\"uller, H., Schillinger, R. \& Uhlemann, S. (2019). Test and characterization of a new post-column imaging energy filter. \textit{Adv Imaging Electron Phys} 212, 35--70. \url{https://doi.org/10.1016/bs.aiep.2019.08.005}
\item Kamijo, K., Shiga, M., Kanomi, S., Miyata, T. \& Jinnai, H. (2026). Unsupervised machine learning for automated crystal orientation mapping on noisy 4D-STEM data. \textit{npj Comput Mater}, advance online publication. \url{https://doi.org/10.1038/s41524-026-02337-x}
\item Kay, S.M. (1998). \textit{Fundamentals of Statistical Signal Processing, Volume II: Detection Theory}. Upper Saddle River, NJ: Prentice Hall.
\item Khaykelson, D., Nero, M. \& Willhammar, T. (2026). Mapping cellulose in the plant cell wall by self-supervised denoising of low-dose 4D-STEM data. arXiv:2612.07499. \url{https://doi.org/10.48550/arXiv.2612.07499}
\item K\"ontges, W., Perkhun, P., Kammerer, J., Alkarsifi, R., W\"urfel, U., Margeat, O., Videlot-Ackermann, C., Simon, J.-J., Schr\"oder, R.R., Ackermann, J. \& Pfannm\"oller, M. (2020). Visualizing morphological principles for efficient photocurrent generation in organic non-fullerene acceptor blends. \textit{Energy Environ Sci} 13, 1259--1268. \url{https://doi.org/10.1039/c9ee03535d}
\item Kraus, I., Wu, M., Rechberger, S., Will, J., Maiti, S., Dengel, K., Kuhlmann, A., Huck, M., L\"uer, L., Bertram, F., Steinr\"uck, H.-G., Unruh, T., Brabec, C.J. \& Spiecker, E. (2026). 3D electron diffraction---the missing slice completing nanoscale analysis of organic solar cells in TEM. \textit{Nat Commun} 17, 3159. \url{https://doi.org/10.1038/s41467-026-70690-y}
\item Kuei, B. \& Gomez, E.D. (2021). Pushing the limits of high-resolution polymer microscopy using antioxidants. \textit{Nat Commun} 12, 153. \url{https://doi.org/10.1038/s41467-020-20363-1}
\item Leijten, Z.J.W.A., Keizer, A.D.A., de With, G. \& Friedrich, H. (2017). Quantitative analysis of electron beam damage in organic thin films. \textit{J Phys Chem C} 121, 10552--10561. \url{https://doi.org/10.1021/acs.jpcc.7b01749}
\item Li, C., Zhou, J., Song, J., Xu, J., Zhang, H., Zhang, X., Guo, J., Zhu, L., Wei, D., Han, G., Min, J., Zhang, Y., Xie, Z., Yi, Y., Yan, H., Gao, F., Liu, F. \& Sun, Y. (2021). Non-fullerene acceptors with branched side chains and improved molecular packing to exceed 18\% efficiency in organic solar cells. \textit{Nat Energy} 6, 605--613. \url{https://doi.org/10.1038/s41560-021-00820-x}
\item Liu, A.C.Y., Neish, M.J., Stokol, G., Buckley, G.A., Smillie, L.A., de Jonge, M.D., Ott, R.T., Kramer, M.J. \& Bourgeois, L. (2013). Systematic mapping of icosahedral short-range order in a melt-spun Zr\textsubscript{36}Cu\textsubscript{64} metallic glass. \textit{Phys Rev Lett} 110, 205505. \url{https://doi.org/10.1103/PhysRevLett.110.205505}
\item Marchese, N., McCray, A.R.C., Tsarfati, Y., Bustillo, K., Marks, A., Salleo, A. \& Ophus, C. (2026). Mapping order in semicrystalline polymers using machine learning of nanobeam electron diffraction. arXiv 2607.16570. \url{https://doi.org/10.48550/arXiv.2607.16570}
\item Mardia, K.V. \& Jupp, P.E. (2000). \textit{Directional Statistics}. Chichester: Wiley. \url{https://doi.org/10.1002/9780470316979}
\item Ophus, C. (2019). Four-dimensional scanning transmission electron microscopy (4D-STEM): From scanning nanodiffraction to ptychography and beyond. \textit{Microsc Microanal} 25, 563--582. \url{https://doi.org/10.1017/S1431927619000497}
\item Ophus, C., Zeltmann, S.E., Bruefach, A., Rakowski, A., Savitzky, B.H., Minor, A.M. \& Scott, M.C. (2022). Automated crystal orientation mapping in py4DSTEM using sparse correlation matching. \textit{Microsc Microanal} 28, 390--403. \url{https://doi.org/10.1017/S1431927622000101}
\item Panova, O., Chen, X.C., Bustillo, K.C., Ophus, C., Bhatt, M.P., Balsara, N. \& Minor, A.M. (2016). Orientation mapping of semicrystalline polymers using scanning electron nanobeam diffraction. \textit{Micron} 88, 30--36. \url{https://doi.org/10.1016/j.micron.2016.05.008}
\item Panova, O., Ophus, C., Takacs, C.J., Bustillo, K.C., Balhorn, L., Salleo, A., Balsara, N. \& Minor, A.M. (2019). Diffraction imaging of nanocrystalline structures in organic semiconductor molecular thin films. \textit{Nat Mater} 18, 860--865. \url{https://doi.org/10.1038/s41563-019-0387-3}
\item Pfannm\"oller, M., Heidari, H., Nanson, L., Lozman, O.R., Chrapa, M., Offermans, T., Nisato, G. \& Bals, S. (2015). Quantitative tomography of organic photovoltaic blends at the nanoscale. \textit{Nano Lett} 15, 6634--6642. \url{https://doi.org/10.1021/acs.nanolett.5b02437}
\item Robert, H.L., Diederichs, B. \& M\"uller-Caspary, K. (2022). Contribution of multiple plasmon scattering in low-angle electron diffraction investigated by energy-filtered atomically resolved 4D-STEM. \textit{Appl Phys Lett} 121, 213502. \url{https://doi.org/10.1063/5.0129692}
\item Savitzky, B.H., Zeltmann, S.E., Hughes, L.A., Brown, H.G., Zhao, S., Pelz, P.M., Pekin, T.C., Barnard, E.S., Donohue, J., Rangel DaCosta, L., Kennedy, E., Xie, Y., Janish, M.T., Schneider, M.M., Herring, P., Gopal, C., Anapolsky, A., Dhall, R., Bustillo, K.C., Ercius, P., Scott, M.C., Ciston, J., Minor, A.M. \& Ophus, C. (2021). py4DSTEM: A software package for four-dimensional scanning transmission electron microscopy data analysis. \textit{Microsc Microanal} 27, 712--743. \url{https://doi.org/10.1017/S1431927621000477}
\item Sigworth, F.J. (2004). Classical detection theory and the cryo-EM particle selection problem. \textit{J Struct Biol} 145, 111--122. \url{https://doi.org/10.1016/j.jsb.2003.10.025}
\item Steinberger, M., Siber, M., Egelhaaf, H.-J., Wu, M., Kraus, I., Will, J., Xie, X., Bu, L., Graetz, J., Unruh, T., L\"uer, L., Spiecker, E., Distler, A., Harting, J., Brabec, C.J. \& Ronsin, O.J.J. (2026). Understanding the effect of the drying rate in process--structure--performance relationships for PM6-Y6 organic solar cells. \textit{Energy Environ Sci} 19, 5730--5748. \url{https://doi.org/10.1039/d6ee00852f}
\item Treacy, M.M.J., Gibson, J.M., Fan, L., Paterson, D.J. \& McNulty, I. (2005). Fluctuation microscopy: a probe of medium range order. \textit{Rep Prog Phys} 68, 2899--2944. \url{https://doi.org/10.1088/0034-4885/68/12/R06}
\item Tsarfati, Y., Bustillo, K.C., Savitzky, B.H., Balhorn, L., Quill, T.J., Marks, A., Donohue, J., Zeltmann, S.E., Takacs, C.J., Giovannitti, A., McCulloch, I., Ophus, C., Minor, A.M. \& Salleo, A. (2025). The hierarchical structure of organic mixed ionic--electronic conductors and its evolution in water. \textit{Nat Mater} 24, 101--108. \url{https://doi.org/10.1038/s41563-024-02016-6}
\item Wochner, P., Gutt, C., Autenrieth, T., Demmer, T., Bugaev, V., Ortiz, A.D., Duri, A., Zontone, F., Gr\"ubel, G. \& Dosch, H. (2009). X-ray cross correlation analysis uncovers hidden local symmetries in disordered matter. \textit{Proc Natl Acad Sci USA} 106, 11511--11514. \url{https://doi.org/10.1073/pnas.0905337106}
\item Wu, M., Harrei\ss{}, C., Ophus, C., Johnson, M., Fink, R.H. \& Spiecker, E. (2022). Seeing structural evolution of organic molecular nano-crystallites using 4D scanning confocal electron diffraction (4D-SCED). \textit{Nat Commun} 13, 2911. \url{https://doi.org/10.1038/s41467-022-30413-5}
\item Wu, M., Stroppa, D.G., Pelz, P. \& Spiecker, E. (2023). Using a fast hybrid pixel detector for dose-efficient diffraction imaging beam-sensitive organic molecular thin films. \textit{J Phys Mater} 6, 045008. \url{https://doi.org/10.1088/2515-7639/acf524}
\item You, S., Metz, J., Boehmer, J., Wu, M., Will, J., Vollh\"uter, J., Neumeier, S., Liao, P.-C., Bachmann, J., Spiecker, E. \& Pelz, P.M. (2026). Automated crystal orientation mapping by analytic azimuthal-harmonic correlation of sparse Bragg peak lists. arXiv:2612.06060. \url{https://doi.org/10.48550/arXiv.2612.06060}
\item Zhu, L., Zhang, M., Xu, J., Li, C., Yan, J., Zhou, G., Zhong, W., Hao, T., Song, J., Xue, X., Zhou, Z., Zeng, R., Zhu, H., Chen, C.-C., MacKenzie, R.C.I., Zou, Y., Nelson, J., Zhang, Y., Sun, Y. \& Liu, F. (2022). Single-junction organic solar cells with over 19\% efficiency enabled by a refined double-fibril network morphology. \textit{Nat Mater} 21, 656--663. \url{https://doi.org/10.1038/s41563-022-01244-y}
\end{refs}
\clearpage
\renewcommand{\thetable}{S\arabic{table}}
\renewcommand{\thefigure}{S\arabic{figure}}
\section*{Supplementary Material}
\addcontentsline{toc}{section}{Supplementary Material}
Tables S1--S4 give the bootstrap intervals of Table 2, the injection benchmark on quiet and occupied blocks, the template mismatch and the detection percentages of all areas. Supplementary Note S1 (at the end of this Supplementary Material, with Tables S5 and S6 and Fig. S1) describes how the two self-supervised denoising pipelines were run and evaluated on the common benchmark. Table S7 tests the Friedel symmetry of the detected reflections; Tables S8 and S9 and Fig. S2 test the noise reference, the threshold rule in each band and the content of the (010) band.

\begin{table}[tbp]
\centering
\setcounter{table}{0}
\caption{Detection percentages of Table 2 with 95\% block-bootstrap intervals (blocks of 10 $\times$ 10 patterns resampled with replacement, threshold re-estimated in every resample, 400 resamples).}
\label{tab:S1}
\scriptsize
\setlength{\tabcolsep}{3pt}
\begin{tabular}{@{}>{\RaggedRight\arraybackslash}p{\dimexpr 0.0934\linewidth-2\tabcolsep\relax}>{\RaggedRight\arraybackslash}p{\dimexpr 0.0633\linewidth-2\tabcolsep\relax}>{\RaggedRight\arraybackslash}p{\dimexpr 0.0878\linewidth-2\tabcolsep\relax}>{\RaggedRight\arraybackslash}p{\dimexpr 0.1059\linewidth-2\tabcolsep\relax}>{\RaggedRight\arraybackslash}p{\dimexpr 0.1059\linewidth-2\tabcolsep\relax}>{\RaggedRight\arraybackslash}p{\dimexpr 0.1059\linewidth-2\tabcolsep\relax}>{\RaggedRight\arraybackslash}p{\dimexpr 0.1059\linewidth-2\tabcolsep\relax}>{\RaggedRight\arraybackslash}p{\dimexpr 0.1202\linewidth-2\tabcolsep\relax}>{\RaggedRight\arraybackslash}p{\dimexpr 0.1059\linewidth-2\tabcolsep\relax}>{\RaggedRight\arraybackslash}p{\dimexpr 0.1059\linewidth-2\tabcolsep\relax}@{}}
\toprule
\textbf{Film} & \textbf{Mode} & \textbf{Band} & \textbf{vDF, MAD} & \textbf{vDF, noise} & \textbf{Polar peaks, per pattern} & \textbf{Polar peaks, pooled} & \textbf{Harmonics} & \textbf{GLRT} & \textbf{GLRT, free width} \\ \midrule
annealed & F & (100) & 19.2 (18.2--20.0) & 47.3 (46.0--48.6) & 19.9 (19.1--20.9) & 32.8 (31.2--34.6) & 47.0 (45.7--48.2) & 59.1 (57.8--60.5) & 59.0 (57.7--60.2) \\
annealed & F & (200) & 6.3 (5.8--6.8) & 9.1 (8.4--9.8) & 2.5 (2.3--2.7) & 2.5 (2.2--2.9) & 7.6 (7.0--8.2) & 13.0 (12.2--13.9) & 13.9 (13.0--14.7) \\
annealed & F & (300) & 9.8 (9.2--10.4) & 16.3 (15.4--17.1) & 5.0 (4.6--5.3) & 7.9 (7.4--8.6) & 11.5 (10.8--12.3) & 22.5 (21.4--23.6) & 24.9 (23.9--25.9) \\
annealed & F & (010) & 5.8 (5.3--6.3) & 57.7 (56.1--59.1) & 11.3 (10.6--12.1) & 19.0 (17.5--20.5) & 56.0 (54.5--57.3) & 67.7 (66.3--69.1) & 72.8 (71.4--74.1) \\
annealed & F & control2 & 0.9 (0.7--1.0) & 0.9 (0.7--1.0) & 0.2 (0.1--0.2) & 0.0 (0.0--0.0) & 1.2 (1.0--1.4) & 1.0 (0.9--1.2) & 1.1 (0.9--1.2) \\
annealed & U & (100) & 18.5 (17.5--19.5) & 46.1 (44.7--47.6) & 8.0 (7.6--8.5) & 8.3 (7.5--9.2) & 44.2 (43.1--45.5) & 54.5 (53.0--55.7) & 54.4 (53.2--55.9) \\
annealed & U & (200) & 3.2 (2.9--3.6) & 4.6 (4.1--5.0) & 1.3 (1.2--1.4) & 1.2 (1.0--1.4) & 4.0 (3.5--4.4) & 5.8 (5.2--6.3) & 5.8 (5.3--6.4) \\
annealed & U & (300) & 7.9 (7.3--8.5) & 11.4 (10.6--12.2) & 2.0 (1.8--2.2) & 1.8 (1.6--2.1) & 7.3 (6.7--7.9) & 14.6 (13.6--15.5) & 15.7 (14.8--16.7) \\
annealed & U & (010) & 8.7 (7.9--9.5) & 52.8 (51.1--54.5) & 4.2 (4.0--4.5) & 2.8 (2.5--3.3) & 51.1 (49.5--52.5) & 60.3 (58.6--61.8) & 64.1 (62.4--65.8) \\
annealed & U & control2 & 1.2 (1.0--1.4) & 1.6 (1.4--1.9) & 0.8 (0.7--0.9) & 0.7 (0.6--0.9) & 1.6 (1.4--1.9) & 1.2 (1.0--1.4) & 1.1 (1.0--1.3) \\
as-cast & F & (100) & 5.1 (4.6--5.6) & 19.1 (18.0--20.0) & 1.9 (1.7--2.1) & 2.3 (1.9--2.7) & 19.5 (18.2--20.5) & 24.6 (23.5--26.2) & 25.2 (24.2--26.3) \\
as-cast & F & (200) & 1.2 (1.0--1.5) & 1.6 (1.3--1.8) & 0.6 (0.5--0.7) & 0.2 (0.1--0.3) & 1.3 (1.1--1.6) & 1.6 (1.3--1.9) & 1.7 (1.4--1.9) \\
as-cast & F & (300) & 1.5 (1.3--1.7) & 1.9 (1.6--2.2) & 1.1 (0.9--1.2) & 2.6 (2.3--3.0) & 1.6 (1.3--1.9) & 2.0 (1.8--2.4) & 2.3 (2.0--2.5) \\
as-cast & F & (010) & 9.4 (8.4--10.3) & 55.3 (53.6--56.8) & 4.1 (3.7--4.5) & 13.5 (12.4--15.0) & 47.6 (45.5--49.1) & 65.5 (63.9--67.4) & 71.5 (70.0--73.0) \\
as-cast & F & control2 & 1.1 (0.9--1.3) & 1.0 (0.8--1.2) & 0.1 (0.1--0.1) & 0.0 (0.0--0.0) & 1.1 (0.9--1.3) & 0.9 (0.7--1.0) & 0.9 (0.8--1.1) \\
as-cast & U & (100) & 2.5 (2.3--2.9) & 11.7 (10.8--12.5) & 0.7 (0.6--0.7) & 1.1 (0.9--1.4) & 9.6 (8.9--10.3) & 12.3 (11.5--13.1) & 12.9 (12.0--13.7) \\
as-cast & U & (200) & 1.0 (0.8--1.2) & 1.2 (1.0--1.5) & 1.0 (0.9--1.1) & 0.9 (0.7--1.1) & 1.2 (1.0--1.5) & 1.1 (0.9--1.3) & 1.2 (1.0--1.4) \\
as-cast & U & (300) & 1.1 (0.9--1.3) & 1.4 (1.3--1.7) & 1.3 (1.2--1.5) & 1.3 (1.1--1.5) & 1.5 (1.2--1.7) & 1.7 (1.5--1.9) & 1.8 (1.6--2.1) \\
as-cast & U & (010) & 10.2 (9.5--11.1) & 43.7 (41.8--45.2) & 1.5 (1.4--1.7) & 1.3 (1.1--1.5) & 37.5 (35.7--39.3) & 52.5 (50.7--54.6) & 58.5 (56.6--60.3) \\
as-cast & U & control2 & 0.9 (0.8--1.1) & 1.1 (1.0--1.3) & 0.5 (0.4--0.6) & 0.6 (0.5--0.8) & 1.0 (0.9--1.2) & 1.1 (0.9--1.3) & 1.2 (1.0--1.3) \\
\bottomrule
\end{tabular}
\end{table}
\begin{table}[tbp]
\centering
\setcounter{table}{1}
\caption{Injection benchmark at amplitude 1 (annealed pair, 1190 blocks): recovery with 95\% bootstrap interval over the blocks; recovery on quiet blocks (no GLRT detection at the block centre before injection; 41\% of the blocks, filtered) and on occupied blocks; rms angle error of all detections at the block centres.}
\label{tab:S2}
\small
\setlength{\tabcolsep}{3pt}
\begin{tabular}{@{}>{\RaggedRight\arraybackslash}p{\dimexpr 0.2362\linewidth-2\tabcolsep\relax}>{\RaggedRight\arraybackslash}p{\dimexpr 0.1890\linewidth-2\tabcolsep\relax}>{\RaggedRight\arraybackslash}p{\dimexpr 0.1181\linewidth-2\tabcolsep\relax}>{\RaggedRight\arraybackslash}p{\dimexpr 0.1339\linewidth-2\tabcolsep\relax}>{\RaggedRight\arraybackslash}p{\dimexpr 0.1339\linewidth-2\tabcolsep\relax}>{\RaggedRight\arraybackslash}p{\dimexpr 0.1890\linewidth-2\tabcolsep\relax}@{}}
\toprule
\textbf{Method} & \textbf{F, all blocks (\%)} & \textbf{F, quiet (\%)} & \textbf{F, occupied (\%)} & \textbf{F, rms angle error (\textdegree{})} & \textbf{U, all blocks (\%)} \\ \midrule
vDF sectors (MAD) & 10.9 (9.2--12.7) & 9.6 & 11.9 & 34 & 7.3 (6.0--8.8) \\
vDF sectors (noise) & 39.2 (36.4--42.0) & 65.2 & 20.9 & 33 & 31.6 (29.0--34.3) \\
polar peaks (per pattern) & 5.4 (4.1--6.8) & 2.8 & 7.2 & 47 & 3.1 (2.1--4.1) \\
polar peaks (pooled) & 30.3 (27.7--32.9) & 35.0 & 27.1 & 36 & 6.7 (5.4--8.2) \\
radial harmonics & 36.0 (33.1--38.8) & 58.7 & 19.9 & 25 & 27.6 (25.0--30.3) \\
GLRT & 55.0 (52.2--57.7) & 92.3 & 28.8 & 32 & 47.5 (44.6--50.4) \\
GLRT (free width) & 53.4 (50.7--56.2) & 90.2 & 27.5 & 32 & 45.5 (42.7--48.4) \\
\bottomrule
\end{tabular}
\end{table}
\begin{table}[tbp]
\centering
\setcounter{table}{2}
\caption{Template mismatch (annealed filtered scan): recovery (\%) of injected (100) pairs whose arcs have the width $\sigma$\textsubscript{$\theta$} given, at equal integrated counts (peak amplitude scaled by 12\textdegree{}/$\sigma$\textsubscript{$\theta$}), for amplitudes 1 and 1.5. The template of the GLRT has $\sigma$\textsubscript{$\theta$} = 12\textdegree{}; the free-width GLRT takes the maximum over 8, 12, 20 and 30\textdegree{}.}
\label{tab:S3}
\footnotesize
\setlength{\tabcolsep}{3pt}
\begin{tabular}{@{}>{\RaggedRight\arraybackslash}p{\dimexpr 0.1285\linewidth-2\tabcolsep\relax}>{\RaggedRight\arraybackslash}p{\dimexpr 0.0844\linewidth-2\tabcolsep\relax}>{\RaggedRight\arraybackslash}p{\dimexpr 0.1089\linewidth-2\tabcolsep\relax}>{\RaggedRight\arraybackslash}p{\dimexpr 0.1089\linewidth-2\tabcolsep\relax}>{\RaggedRight\arraybackslash}p{\dimexpr 0.1089\linewidth-2\tabcolsep\relax}>{\RaggedRight\arraybackslash}p{\dimexpr 0.1089\linewidth-2\tabcolsep\relax}>{\RaggedRight\arraybackslash}p{\dimexpr 0.1336\linewidth-2\tabcolsep\relax}>{\RaggedRight\arraybackslash}p{\dimexpr 0.1089\linewidth-2\tabcolsep\relax}>{\RaggedRight\arraybackslash}p{\dimexpr 0.1089\linewidth-2\tabcolsep\relax}@{}}
\toprule
\textbf{Amplitude} & \textbf{$\sigma$\textsubscript{$\theta$} (\textdegree{})} & \textbf{vDF, MAD} & \textbf{vDF, noise} & \textbf{Polar peaks, per pattern} & \textbf{Polar peaks, pooled} & \textbf{Harmonics} & \textbf{GLRT} & \textbf{GLRT, free width} \\ \midrule
1 & 6 & 22.4 & 56.8 & 12.3 & 59.5 & 39.6 & 69.9 & 70.2 \\
1 & 12 & 10.4 & 39.0 & 5.8 & 28.7 & 36.0 & 54.9 & 53.3 \\
1 & 20 & 3.8 & 15.0 & 3.0 & 10.8 & 28.7 & 26.0 & 27.5 \\
1 & 30 & 1.6 & 5.5 & 1.7 & 5.2 & 18.0 & 8.6 & 10.7 \\
1.5 & 6 & 50.3 & 75.5 & 43.5 & 88.1 & 59.9 & 82.7 & 82.9 \\
1.5 & 12 & 25.0 & 63.0 & 18.1 & 70.2 & 57.2 & 73.9 & 72.2 \\
1.5 & 20 & 6.9 & 35.0 & 6.0 & 29.7 & 47.9 & 50.2 & 52.1 \\
1.5 & 30 & 2.5 & 10.6 & 3.3 & 10.5 & 33.0 & 17.0 & 24.1 \\
\bottomrule
\end{tabular}
\end{table}
\begin{table}[tbp]
\centering
\setcounter{table}{3}
\caption{Reproducibility between areas: detection percentages with the control-band rule of each area, (100) and (010), for the six as-cast areas (recording order) and the two extra annealed filtered areas (2.734 nm step, 27\% higher dose than the annealed pair; no unfiltered partner). Last column: GLRT false alarms in control2 (\%).}
\label{tab:S4}
\scriptsize
\setlength{\tabcolsep}{3pt}
\begin{tabular}{@{}>{\RaggedRight\arraybackslash}p{\dimexpr 0.0880\linewidth-2\tabcolsep\relax}>{\RaggedRight\arraybackslash}p{\dimexpr 0.1833\linewidth-2\tabcolsep\relax}>{\RaggedRight\arraybackslash}p{\dimexpr 0.0633\linewidth-2\tabcolsep\relax}>{\RaggedRight\arraybackslash}p{\dimexpr 0.0836\linewidth-2\tabcolsep\relax}>{\RaggedRight\arraybackslash}p{\dimexpr 0.1157\linewidth-2\tabcolsep\relax}>{\RaggedRight\arraybackslash}p{\dimexpr 0.0836\linewidth-2\tabcolsep\relax}>{\RaggedRight\arraybackslash}p{\dimexpr 0.0836\linewidth-2\tabcolsep\relax}>{\RaggedRight\arraybackslash}p{\dimexpr 0.1157\linewidth-2\tabcolsep\relax}>{\RaggedRight\arraybackslash}p{\dimexpr 0.0836\linewidth-2\tabcolsep\relax}>{\RaggedRight\arraybackslash}p{\dimexpr 0.0997\linewidth-2\tabcolsep\relax}@{}}
\toprule
\textbf{Film} & \textbf{Area} & \textbf{Mode} & \textbf{(100) vDF noise} & \textbf{(100) harmonics} & \textbf{(100) GLRT} & \textbf{(010) vDF noise} & \textbf{(010) harmonics} & \textbf{(010) GLRT} & \textbf{control2 GLRT} \\ \midrule
as-cast & P3HT\_\allowbreak{}WO & F & 18.5 & 21.0 & 26.2 & 56.2 & 50.2 & 67.6 & 0.9 \\
as-cast & P3HT\_\allowbreak{}WO\_\allowbreak{}0001 & F & 18.4 & 19.8 & 25.9 & 54.3 & 48.8 & 65.2 & 1.0 \\
as-cast & P3HT\_\allowbreak{}WO\_\allowbreak{}0002 & F & 19.1 & 19.5 & 24.6 & 55.3 & 47.6 & 65.5 & 0.9 \\
as-cast & P3HT\_\allowbreak{}WO\_\allowbreak{}0003 & U & 11.7 & 9.6 & 12.3 & 43.7 & 37.5 & 52.5 & 1.1 \\
as-cast & P3HT\_\allowbreak{}WO\_\allowbreak{}0004 & U & 12.2 & 10.1 & 13.1 & 43.6 & 37.2 & 54.1 & 1.0 \\
as-cast & P3HT\_\allowbreak{}WO\_\allowbreak{}0005 & F & 17.4 & 19.6 & 25.1 & 57.5 & 49.9 & 67.2 & 1.2 \\
annealed & P3HT\_\allowbreak{}10min & F & 53.4 & 51.3 & 64.3 & 63.6 & 60.4 & 70.6 & 1.1 \\
annealed & P3HT\_\allowbreak{}10min\_\allowbreak{}0001 & F & 57.6 & 55.8 & 67.5 & 64.2 & 63.2 & 73.3 & 1.0 \\
\bottomrule
\end{tabular}
\end{table}
\begin{table}[tbp]
\centering
\setcounter{table}{6}
\caption{Friedel symmetry of the detected reflections in the four main scans. Strong pairs: GLRT pair detections with a pair amplitude of at least 8 times its noise. The amplitudes of the two arcs, A($\varphi$) and A($\varphi$ + 180\textdegree{}), were fitted jointly at the detected orientation, with a variance that includes the counts of the arcs. Ratio: interquartile range of A($\varphi$ + 180\textdegree{})/A($\varphi$) of the strong pairs, measured and (in brackets) simulated for perfect Friedel pairs with the measured noise; the median ratio was 0.97--1.00 in all rows. 180\textdegree{} $\pm$ 5\textdegree{}: percentage of strong pairs whose two arcs, located independently within $\pm$30\textdegree{} of the detected orientation, lie 180\textdegree{} $\pm$ 5\textdegree{} apart. $\varepsilon$: rms of (A\textsubscript{+} $-$ A\textsubscript{$-$})/(A\textsubscript{+} + A\textsubscript{$-$}) of the strong pairs after subtraction of the counting noise, with 95\% block-bootstrap interval (10 $\times$ 10 patterns); 'azimuth removed': after subtraction of the median asymmetry at the same detector azimuth, which is common to all patterns. Single arcs: a search for one arc anywhere on the ring, without assuming a pair, with its own 1\%-false-alarm threshold from the control band; strong arcs: z $\geq$ 8; partner: z of the opposite position above 2; no partner: z of the opposite position below 1. For kinematic diffraction, the curvature of the Ewald sphere makes the two arcs of a tilted crystallite unequal by less than 0.3\% at (100) and, at (010), by up to 5\% for crystallites 10 nm thick along the beam and up to 20\% for 20 nm.}
\label{tab:S7}
\scriptsize
\setlength{\tabcolsep}{3pt}
\begin{tabular}{@{}>{\RaggedRight\arraybackslash}p{\dimexpr 0.0878\linewidth-2\tabcolsep\relax}>{\RaggedRight\arraybackslash}p{\dimexpr 0.0633\linewidth-2\tabcolsep\relax}>{\RaggedRight\arraybackslash}p{\dimexpr 0.0633\linewidth-2\tabcolsep\relax}>{\RaggedRight\arraybackslash}p{\dimexpr 0.0861\linewidth-2\tabcolsep\relax}>{\RaggedRight\arraybackslash}p{\dimexpr 0.1141\linewidth-2\tabcolsep\relax}>{\RaggedRight\arraybackslash}p{\dimexpr 0.0588\linewidth-2\tabcolsep\relax}>{\RaggedRight\arraybackslash}p{\dimexpr 0.1251\linewidth-2\tabcolsep\relax}>{\RaggedRight\arraybackslash}p{\dimexpr 0.1251\linewidth-2\tabcolsep\relax}>{\RaggedRight\arraybackslash}p{\dimexpr 0.0861\linewidth-2\tabcolsep\relax}>{\RaggedRight\arraybackslash}p{\dimexpr 0.0975\linewidth-2\tabcolsep\relax}>{\RaggedRight\arraybackslash}p{\dimexpr 0.0929\linewidth-2\tabcolsep\relax}@{}}
\toprule
\textbf{Film} & \textbf{Mode} & \textbf{Band} & \textbf{Strong pairs} & \textbf{Ratio, IQR (Friedel + noise)} & \textbf{180\textdegree{} $\pm$ 5\textdegree{} (\%)} & \textbf{$\varepsilon$ (95\% CI)} & \textbf{$\varepsilon$, azimuth removed} & \textbf{Strong single arcs} & \textbf{Partner (\%)} & \textbf{No partner} \\ \midrule
annealed & F & (100) & 15893 & 0.87--1.14 (0.89--1.13) & 96 & 0.046 (0.042--0.050) & 0.040 (0.035--0.044) & 9159 & 100.0 & 0 \\
annealed & F & (010) & 3859 & 0.82--1.14 (0.86--1.16) & 96 & 0.068 (0.056--0.077) & 0.060 (0.047--0.070) & 793 & 100.0 & 0 \\
annealed & U & (100) & 8826 & 0.86--1.17 (0.85--1.17) & 95 & 0.017 (0.000--0.033) & 0.000 (0.000--0.018) & 4881 & 99.9 & 0 \\
annealed & U & (010) & 2551 & 0.82--1.15 (0.87--1.15) & 95 & 0.075 (0.063--0.086) & 0.070 (0.057--0.082) & 583 & 100.0 & 0 \\
as-cast & F & (100) & 426 & 0.83--1.13 (0.87--1.14) & 96 & 0.037 (0.000--0.059) & 0.026 (0.000--0.055) & 145 & 100.0 & 0 \\
as-cast & F & (010) & 1803 & 0.81--1.19 (0.86--1.16) & 98 & 0.080 (0.063--0.096) & 0.069 (0.051--0.085) & 280 & 100.0 & 0 \\
as-cast & U & (100) & 51 & 0.88--1.19 (0.85--1.17) & 100 & 0.027 (0.000--0.098) & 0.027 (0.000--0.100) & 18 & 100.0 & 0 \\
as-cast & U & (010) & 639 & 0.85--1.14 (0.87--1.15) & 98 & 0.064 (0.032--0.087) & 0.051 (0.000--0.079) & 109 & 100.0 & 0 \\
\bottomrule
\end{tabular}
\end{table}
\begin{table}[tbp]
\centering
\setcounter{table}{7}
\caption{Noise reference of the (100) band. $\alpha$\textsubscript{m}: noise factor of the azimuthal order m (band sum, average anisotropy and ZB-core model removed, pooled), which for odd m contains no centrosymmetric signal; $\alpha$, control: $\alpha$\textsubscript{3} of the control band; $\alpha$\textsubscript{3}, quiet: $\alpha$\textsubscript{3} of the patterns without a harmonic or GLRT (100) detection within two probe pitches. Detections (\%) and $\langle$z\textsuperscript{2}$\rangle$ $-$ 2 with the three-fold reference of the main text / with the mean of $\alpha$\textsubscript{5} and $\alpha$\textsubscript{7}, thresholds unchanged (control band). In the other bands of all scans, $\alpha$\textsubscript{3} agreed with $\alpha$\textsubscript{5} and $\alpha$\textsubscript{7} within 0.08.}
\label{tab:S8}
\scriptsize
\setlength{\tabcolsep}{3pt}
\begin{tabular}{@{}>{\RaggedRight\arraybackslash}p{\dimexpr 0.1050\linewidth-2\tabcolsep\relax}>{\RaggedRight\arraybackslash}p{\dimexpr 0.1680\linewidth-2\tabcolsep\relax}>{\RaggedRight\arraybackslash}p{\dimexpr 0.0633\linewidth-2\tabcolsep\relax}>{\RaggedRight\arraybackslash}p{\dimexpr 0.0560\linewidth-2\tabcolsep\relax}>{\RaggedRight\arraybackslash}p{\dimexpr 0.0560\linewidth-2\tabcolsep\relax}>{\RaggedRight\arraybackslash}p{\dimexpr 0.0560\linewidth-2\tabcolsep\relax}>{\RaggedRight\arraybackslash}p{\dimexpr 0.0884\linewidth-2\tabcolsep\relax}>{\RaggedRight\arraybackslash}p{\dimexpr 0.0700\linewidth-2\tabcolsep\relax}>{\RaggedRight\arraybackslash}p{\dimexpr 0.1202\linewidth-2\tabcolsep\relax}>{\RaggedRight\arraybackslash}p{\dimexpr 0.1120\linewidth-2\tabcolsep\relax}>{\RaggedRight\arraybackslash}p{\dimexpr 0.1050\linewidth-2\tabcolsep\relax}@{}}
\toprule
\textbf{Film} & \textbf{Area} & \textbf{Mode} & \textbf{$\alpha$\textsubscript{3}} & \textbf{$\alpha$\textsubscript{5}} & \textbf{$\alpha$\textsubscript{7}} & \textbf{$\alpha$, control} & \textbf{$\alpha$\textsubscript{3}, quiet} & \textbf{Harmonics (\%)} & \textbf{GLRT (\%)} & \textbf{$\langle$z\textsuperscript{2}$\rangle$ $-$ 2} \\ \midrule
annealed & P3HT\_\allowbreak{}TA10min & F & 3.19 & 1.94 & 1.91 & 1.71 & 4.55 & 47.0 / 59.6 & 59.1 / 71.4 & 21.1 / 36.2 \\
annealed & P3HT\_\allowbreak{}TA10min\_\allowbreak{}0001 & U & 2.02 & 1.91 & 1.86 & 1.67 & 2.00 & 44.2 / 46.1 & 54.5 / 56.5 & 17.1 / 18.5 \\
annealed (extra area) & P3HT\_\allowbreak{}10min & F & 3.07 & 1.97 & 1.98 & 1.70 & 4.45 & 51.3 / 61.7 & 64.3 / 74.2 & 24.7 / 39.5 \\
annealed (extra area) & P3HT\_\allowbreak{}10min\_\allowbreak{}0001 & F & 3.15 & 2.02 & 1.97 & 1.73 & 4.34 & 55.8 / 66.1 & 67.5 / 76.8 & 29.4 / 47.7 \\
as-cast & P3HT\_\allowbreak{}WO\_\allowbreak{}0002 & F & 1.86 & 1.75 & 1.75 & 1.71 & 1.81 & 19.5 / 21.2 & 24.6 / 26.7 & 4.6 / 5.0 \\
as-cast & P3HT\_\allowbreak{}WO\_\allowbreak{}0003 & U & 1.77 & 1.76 & 1.74 & 1.77 & 1.78 & 9.6 / 9.8 & 12.3 / 12.5 & 2.0 / 2.0 \\
\bottomrule
\end{tabular}
\end{table}
\begin{table}[tbp]
\centering
\setcounter{table}{8}
\caption{In-band false-alarm rate of the 1\% rule. Antisymmetric GLRT: the GLRT of equation (5) with the template arc($\varphi$) $-$ arc($\varphi$ + 180\textdegree{}), its one-fold component removed, on the same residual, weights and 36 orientations as the pair GLRT; it is orthogonal to every centrosymmetric signal. Its exceedance of the control-band threshold of the pair GLRT estimates the false-alarm rate in each band (95\% block-bootstrap interval); for pure Poisson noise (every band replaced by Poisson counts of its isotropic mean), it was 0.6--1.0\% at the 99th percentile of the pair GLRT, i.e. slightly below 1\%. Three-fold z: the same estimate for the radial harmonics. Threshold: control-band threshold of the pair GLRT / 99th percentile of the antisymmetric GLRT in the band; GLRT detections (\%) with the control-band threshold / with the in-band threshold.}
\label{tab:S9}
\footnotesize
\setlength{\tabcolsep}{3pt}
\begin{tabular}{@{}>{\RaggedRight\arraybackslash}p{\dimexpr 0.1061\linewidth-2\tabcolsep\relax}>{\RaggedRight\arraybackslash}p{\dimexpr 0.0696\linewidth-2\tabcolsep\relax}>{\RaggedRight\arraybackslash}p{\dimexpr 0.1061\linewidth-2\tabcolsep\relax}>{\RaggedRight\arraybackslash}p{\dimexpr 0.2367\linewidth-2\tabcolsep\relax}>{\RaggedRight\arraybackslash}p{\dimexpr 0.1551\linewidth-2\tabcolsep\relax}>{\RaggedRight\arraybackslash}p{\dimexpr 0.1632\linewidth-2\tabcolsep\relax}>{\RaggedRight\arraybackslash}p{\dimexpr 0.1632\linewidth-2\tabcolsep\relax}@{}}
\toprule
\textbf{Film} & \textbf{Mode} & \textbf{Band} & \textbf{Antisymmetric GLRT above threshold (\%)} & \textbf{Three-fold z above threshold (\%)} & \textbf{Threshold, control / in-band} & \textbf{GLRT (\%), control / in-band} \\ \midrule
annealed & F & (100) & 1.25 (1.07--1.47) & 0.90 & 3.91 / 4.09 & 59.1 / 56.7 \\
annealed & F & (200) & 0.30 (0.24--0.37) & 0.33 & 3.91 / 3.43 & 13.0 / 18.6 \\
annealed & F & (300) & 0.24 (0.18--0.33) & 0.30 & 3.91 / 3.38 & 22.5 / 30.1 \\
annealed & F & (010) & 0.28 (0.21--0.36) & 0.38 & 3.91 / 3.43 & 67.7 / 76.8 \\
annealed & F & control & 0.19 (0.14--0.26) & 0.27 & 3.91 / 3.38 & 1.0 / 3.4 \\
annealed & F & control2 & 0.26 (0.19--0.34) & 0.30 & 3.91 / 3.44 & 1.0 / 2.8 \\
annealed & U & (100) & 1.11 (0.92--1.31) & 0.66 & 3.57 / 3.61 & 54.5 / 53.7 \\
annealed & U & (200) & 0.47 (0.36--0.57) & 0.60 & 3.57 / 3.33 & 5.8 / 7.8 \\
annealed & U & (300) & 0.55 (0.42--0.66) & 0.70 & 3.57 / 3.35 & 14.6 / 17.2 \\
annealed & U & (010) & 0.60 (0.50--0.73) & 0.73 & 3.57 / 3.39 & 60.3 / 64.4 \\
annealed & U & control & 0.52 (0.42--0.64) & 0.61 & 3.57 / 3.35 & 1.0 / 1.8 \\
annealed & U & control2 & 0.47 (0.38--0.58) & 0.71 & 3.57 / 3.33 & 1.2 / 2.2 \\
as-cast & F & (100) & 0.57 (0.48--0.73) & 0.77 & 3.68 / 3.49 & 24.6 / 28.6 \\
as-cast & F & (200) & 0.38 (0.30--0.48) & 0.68 & 3.68 / 3.36 & 1.6 / 3.0 \\
as-cast & F & (300) & 0.40 (0.32--0.51) & 0.75 & 3.68 / 3.36 & 2.0 / 3.7 \\
as-cast & F & (010) & 0.46 (0.37--0.58) & 0.74 & 3.68 / 3.39 & 65.5 / 71.8 \\
as-cast & F & control & 0.38 (0.29--0.48) & 0.71 & 3.68 / 3.38 & 1.0 / 2.0 \\
as-cast & F & control2 & 0.43 (0.35--0.56) & 0.80 & 3.68 / 3.41 & 0.9 / 1.8 \\
as-cast & U & (100) & 0.79 (0.64--0.93) & 0.87 & 3.41 / 3.33 & 12.3 / 13.5 \\
as-cast & U & (200) & 0.73 (0.60--0.85) & 0.95 & 3.41 / 3.31 & 1.1 / 1.5 \\
as-cast & U & (300) & 0.81 (0.67--0.97) & 0.97 & 3.41 / 3.35 & 1.7 / 2.0 \\
as-cast & U & (010) & 0.83 (0.70--0.98) & 0.99 & 3.41 / 3.35 & 52.5 / 54.1 \\
as-cast & U & control & 0.78 (0.65--0.93) & 0.91 & 3.41 / 3.33 & 1.0 / 1.2 \\
as-cast & U & control2 & 0.82 (0.67--0.97) & 0.95 & 3.41 / 3.34 & 1.1 / 1.4 \\
\bottomrule
\end{tabular}
\end{table}
\begin{figure}[tbp]
\centering
\includegraphics[width=\linewidth]{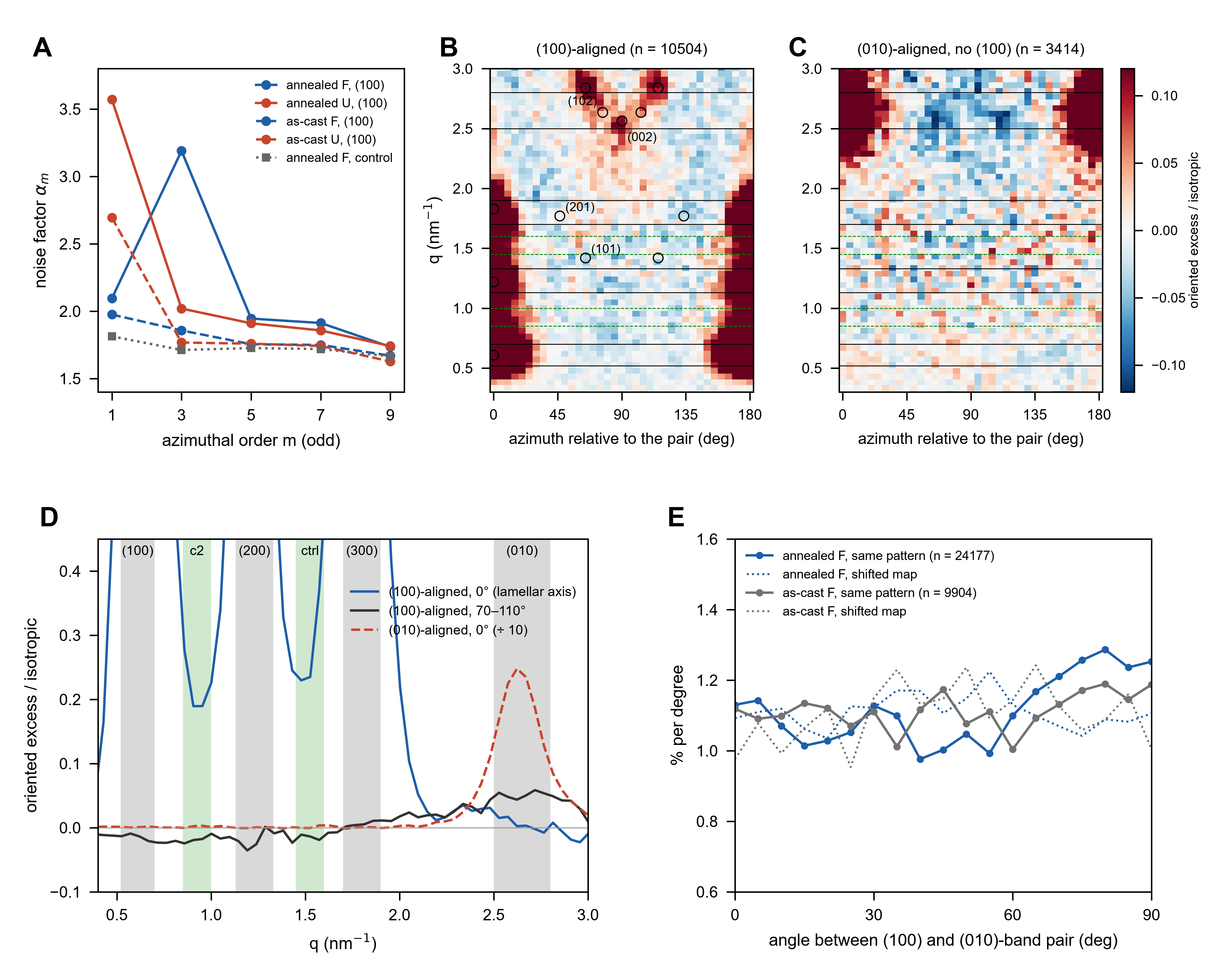}
\setcounter{figure}{1}
\caption{Checks of the noise reference, the control bands and the (010) band. (A) Noise factor $\alpha$\textsubscript{m} of the odd azimuthal orders in the (100) band of the four scans and in the control band of the filtered annealed scan; odd orders contain no centrosymmetric signal (Table S8). (B) Mean of the filtered annealed patterns with a strong single (100) pair (GLRT score above twice the threshold, no second pair), each minus its scaled scan-mean pattern and turned so that the pair lies at 0\textdegree{} and 180\textdegree{}: oriented excess relative to the isotropic intensity at each q, Friedel-folded; lines: bands (dashed: control bands); circles: (h0l) positions for a = 1/q(100) and c = 0.78 nm. (C) The same for strong (010)-band pairs without a (100) detection. (D) Profiles of (B) along the pair (0\textdegree{}) and at 70--110\textdegree{}, and of (C) along the pair (divided by 10); shaded: bands. (E) Angle between the (100) and the (010)-band GLRT detections of the same pattern, filtered scans, and with the (010)-band map shifted by 60 probe positions (chance).}
\label{fig:S2}
\end{figure}

\clearpage\phantomsection\addcontentsline{toc}{section}{Supplementary Note S1}


\section*{Supplementary material}

# Supplementary Note S1. Self-supervised denoising pipelines on the common benchmark

The Discussion compares two self-supervised denoising pipelines with the peak detection methods of the main text: the pipeline of Kamijo et al. (2026), re-implemented from its description, and the blind-patch denoiser of Khaykelson et al. (2026), run with the published code. This note describes how both were applied to our data and evaluated, and gives the numbers behind the statements in the Discussion (Tables S5 and S6, Fig. S1).

## *S1.1 Common benchmark*

Data and rules are those of the main text. The four main scans (annealed and as-cast film, each filtered and unfiltered at equal dose) were analyzed as binned patterns ($2 \times 2$ probe positions). The blind patch worked on the polar grid of the main text (1 pixel × 5°), the pipeline of Kamijo et al. on its own polar transform (S1.2). Two threshold rules were used.

*Rule 1 (common rule).* The threshold is the 99th percentile of the same score in the control band (1.45–1.60 $nm^{-1}$), i.e. a nominal false-alarm rate of 1%, checked in a second reflection-free band, control2 (0.85–1.00 $nm^{-1}$). This is the rule of all methods in the main text.

*Rule 2 (matched detection fraction).* Every score is thresholded so that it detects the same fraction of the (100) band as the GLRT on the same scan; for the injected scans the threshold of the uninjected scan is kept. Rule 2 does not need a valid null distribution and compares how well a score ranks the patterns. It was needed because the denoised scores did not satisfy rule 1 (S1.4). Under rule 2 the GLRT reproduces its rule-1 result by construction; the radial harmonics and the pooled polar peaks were recomputed on the same injected scans.

*Injection.* As in the main text (Table 4): identical (100) Friedel pairs ($\sigma_\theta = 12°$, random orientation) added with Poisson counts to $3 \times 3$ blocks of patterns on a 7-pattern grid (1190 blocks) of the annealed F and U scans, at seven amplitudes from 0.1 to 1.5 relative to the filtered isotropic intensity at q(100). Recovery is the fraction of block centers detected within ±15° of the injected orientation minus the rate without injection, with 95% bootstrap intervals over the blocks. The trained denoisers were trained on the uninjected scan and applied unchanged to the injected scans.

*Real data.* Without a ground truth, the detections of each score were compared with those of the GLRT at matched detection fraction (rule 2): the share of its detections that the GLRT also makes (chance level = the GLRT fraction) and the share of these with orientations within 15° of the GLRT orientation (chance 17%).

### ***S1.2 Pipeline of Kamijo et al. (2026), re-implemented***

The code was not available, so the pipeline was re-implemented from the paper: patterns cropped to $144 \times 144$ pixels around the zero beam, optionally denoised by a self-supervised blind-spot network (2D-SSD: per pattern; 4D-SSD: with the neighboring probe positions), high-pass filtered, log-transformed, mapped to polar coordinates and Fourier-transformed along the azimuth. The detection score is the modulus of the band sum of the second azimuthal Fourier component minus its scan mean, per pattern and pooled with $\sigma = 1$ probe pitch ($\sigma 1$). The denoisers were trained on each uninjected scan ($16$ epochs $\times$ $600$ batches of 8 patterns; Anscombe transform with its exact unbiased inverse) and evaluated with rule 1 at the injected amplitudes 0.2, 0.5 and 1.0. The pipeline was developed for cryogenic isotactic polystyrene recorded with a counting direct-electron detector at about two orders of magnitude more electrons per pattern, with a beam stopper.

### ***S1.3 Blind-patch denoiser of Khaykelson et al. (2026)***

The published code (denoise4dstem, MIT licence, commit 22b631c) was used without changes for the network and its training. The input is the authors' standard treatment of each polar pattern: the azimuthal median at each radius is subtracted and the result is divided by its standard deviation (the flattened pattern). We used radii of 8–43 pixels (0.38–2.05 $nm^{-1}$ for the annealed scans), which contain the (100) reflection, control2 and the control band and exclude the core of the zero beam.

*Hidden patch.* The patch was set from the measured noise correlation, as in the paper. The integer counts of each binned pattern (raw frames, masked pixels set to zero) were split at random into two binomial halves, both halves were mapped onto the polar grid, and the correlation between the halves was calculated as a function of the radial and azimuthal offset, minus the same correlation with the next pattern of the scan as a control. Independent counts give zero at every offset. At the (100) radii of the annealed F scan the correlation was 0.12 at zero offset, 0.08 and 0.03 at one and two radial bins and 0.08 at one azimuthal bin, and at most 0.02 beyond (Fig. S1a); the hidden patch was therefore $5 \times 3$ bins ($\pm 2$ radial, $\pm 1$ azimuthal). On the detector grid, the correlation between neighboring pixels was 0.18 and the halves correlation after $2 \times 2$ binning 0.17, about half the values reported for the Medipix3 of the cellulose data (0.39 and 0.33). The paper used $7 \times 3$ bins on a grid of 1 pixel $\times$ $2°$.

*Network and training.* Seven dilated convolutional layers (64 channels, about 222 000 parameters, receptive field 45 bins), circular padding in azimuth, odd azimuthal harmonics of the output set to zero (Friedel symmetry); in training, a patch around each target on a grid of

spacing 8 is replaced by the same region of another pattern turned at random, and the loss is the squared error at the targets (Adam, learning rate $2 \times 10^{-3}$ with cosine schedule, batches of 32). In use, the 64 grid offsets are applied in turn and the output is flattened again. As in the paper, the patterns of even and odd scan rows were denoised by two networks, each trained on the other rows. We trained each network on 6000 patterns for 20 epochs of four passes (the paper: all patterns, 30 epochs). With the learning rate of the paper, the training diverged on both as-cast scans: the output became constant, so that nothing could be detected; these two scans were therefore trained with $1 \times 10^{-3}$, which converged.

To test whether the shorter training limited the result, the annealed F scan was denoised again with the training size of the paper: each network trained on all 30 000 patterns of the other rows for 30 epochs (learning rate $2 \times 10^{-3}$, no divergence). This did not change the result. The amplitude for 20% recovery under rule 2 was 0.77 with the ring fit and $\sigma1$ and 0.82 with the ring fit, compared with 0.73 and 0.84 with the shorter training, 0.58 for the flattened input and 0.54 for the GLRT (Table S5). On the real scan, 89% of its detections were also made by the GLRT (88% with the shorter training). The longer training made the continuation along the radius stronger: under rule 1 the false alarms of the ring fit in control2 rose from 3.0% to 11.4% (with $\sigma1$ from 4.4% to 12.9%), and the correlation of the (100) and control2 band sums from $r = 0.68$ to 0.76.

*Scores.* (i) Ring fit: the modulus of the band sum of the second azimuthal Fourier coefficient of the denoised pattern minus its scan mean, with the orientation from its phase; this is the direction estimate of the paper. (ii) Peak: the height of the highest bin of the Friedel-folded azimuthal profile of the band, with the orientation of that bin, a polar version of the peak finding on symmetrized patterns in the paper. Both were computed per pattern and pooled with $\sigma = 1$ probe pitch, for the denoised patterns and, as a control without the network, for the flattened input. Training and denoising took 20–60 min per scan and about 20 min per injected scan on one NVIDIA RTX 4080 SUPER shared by up to three jobs.

### *S1.4 Results*

*Rule 1 does not hold for the denoised scores.* With the threshold from the control band, the denoised ring fit gave false alarms in control2 of 3–44% and the pooled ring fit 4–71% (nominal 1%; Table S6), the peak scores up to 100%. The flattened input without the network is not noise-normalized either (2–15%). The network carries the (100) direction along the radius into the reflection-free bands, visible as radial streaks at the azimuth of strong arcs (Fig. S1b): the band sums of the second Fourier coefficient at (100) and in control2 correlated

with $r = 0.68$ (annealed F) and 0.76 (annealed U) after denoising, compared with 0.16 and 0.15 before. A reflection-free band therefore no longer measures the noise of the denoised patterns, and the false-alarm rate of the denoised scores cannot be calibrated with it. The re-implemented pipeline of Kamijo et al. also exceeded the nominal rate after denoising on three of the four scans (σ1 variants 2.3–13%; as-cast U 0.6–1.3%), for a different reason: the high-pass filter and the logarithm make the noise depend on the count level and hence on the radius.

*Injection.* At matched detection fraction (rule 2), the blind patch recovered fewer injected pairs than its own input at every amplitude, on both annealed scans, and clearly fewer than the GLRT (Table S5, Fig. S1c,d). The amplitude needed for 20% recovery with the ring fit and σ1 was 0.73 (F) and 0.96 (U), compared with 0.58 and 0.72 for the flattened input, 0.60 and 0.73 for the radial harmonics, and 0.54 and 0.60 for the GLRT. Under rule 1, too, the blind patch stayed below its own input (0.63 versus 0.50 for F, 0.91 versus 0.66 for U), both at false-alarm rates above the nominal rate. The pipeline of Kamijo et al. with trained denoisers, under rule 1 and therefore at a higher false-alarm rate, recovered more weak pairs than the harmonics and, at the lowest amplitudes, than the GLRT (Table S5).

*Real data.* Where the arcs are strong (annealed scans), the denoised and the flattened ring fit selected nearly the same patterns as the GLRT. Where they are weak (as-cast scans), the denoised patterns lost them: the share of detections also made by the GLRT fell to 53% (flattened 66%) on the as-cast F scan and to 11% (flattened 53%) on the as-cast U scan, the chance level (Table S6, Fig. S1e).

### *S1.5 Interpretation*

Three properties of our data explain why the blind patch did not help detection here, although it worked for cellulose. (i) Geometry: the (100) reflection lies 11–17 pixels from the zero-beam center. A measured (100) arc (median full width at half maximum 10°) spans about two pixels in azimuth there, and one pixel spans 3–5°. The patch that has to be hidden because of charge sharing (±2 pixels radially, ±5° azimuthally) covers most of an arc, so each arc bin is predicted from the Friedel mate and from the continuation along the radius rather than from the arc itself. The cellulose reflections lie at about 45–70 pixels, where the patch is small compared with an arc. (ii) Counts: the binned patterns of the annealed scans contain about 11 000–16 000 counts, the cellulose patterns about 333 000. A network trained on the squared error returns the expected value of a pixel given its surroundings, which pulls weak features toward the featureless background and keeps strong ones (Fig. S1b). (iii) Learned

structure: in the annealed film the (100) arcs come with (200) and (300) arcs at the same azimuth; the network learned this and extends the arc direction along the radius, which helps the display of strong patterns but makes the false-alarm rate uncheckable in reflection-free bands. The evaluation in the paper did not require a false-alarm rate: it compared single patterns with a second scan, counted arcs above the Rose criterion, and accepted a Friedel pair within 10° of a reference direction taken from the 24 neighboring positions.

### ***S1.6 Limitations of this benchmark***

(i) Our adaptation differs from the paper in the polar grid (5° instead of 2° bins, set by the main analysis), the patch ($5 \times 3$ instead of $7 \times 3$, from our own correlation measurement, which hides less of each arc), the training size (see the control run in S1.3) and, for the as-cast scans, the learning rate. (ii) The injected pairs have no higher orders, whereas the real annealed arcs have; a network that learned this association may treat injected pairs as less likely. The comparison on real data does not depend on injection and shows the same loss for weak arcs. (iii) Our scores are polar versions of the ring fit and the peak finding of the paper; the py4DSTEM peak finding on back-mapped patterns was not repeated. (iv) The GLRT is not a ground truth for the real data; agreement with it measures consistency, not correctness. (v) The pipeline of Kamijo et al. was re-implemented without access to its code, and differences in details cannot be excluded.

Scripts (with the data): fu_19_kamijo.py, fu_19b_kamijo_check.py, fu_19d_ssd.py, fu_19e_kamijo_ssd.py (Kamijo et al.); fu_21a_charge_sharing.py (noise correlation, hidden patch), fu_21b_blindpatch.py (training and denoising), fu_21c_blindpatch_eval.py (scores, rules 1 and 2), fu_21d_blindpatch_fig.py (Fig. S1).

Table S5. Injection benchmark on the annealed pair. Rule 1: threshold from the control band, with the false alarms in control2 of the uninjected filtered / unfiltered scan; rule 2: every score thresholded at the (100) detection fraction of the GLRT on the same scan. Recovery (%) of injected (100) pairs at the right orientation (±15°) minus the rate without injection, at the injected amplitudes given (relative to the filtered isotropic intensity at q(100)), and the amplitude at which the recovery reaches 20% (filtered / unfiltered; – not determined, the Kamijo pipeline was run at three amplitudes only). σ1: pooled with $\sigma = 1$ probe pitch. †Control run with the training size of the paper (all patterns, 30 epochs), annealed F only (S1.3).

| Rule | Method | False alarms in control2, F / U (%) | F, A = 0.2 | F, A = 0.5 | F, A = 1.0 | U, A = 1.0 | A for 20%, F / U |
| --- | --- | --- | --- | --- | --- | --- | --- |
| 1 | Radial harmonics | 1.2 / 1.6 | 4.0 | 13.2 | 36.0 | 27.6 | 0.66 / 0.80 |

| | | | | | | | |
|---|---|---|---|---|---|---|---|
| 1 | GLRT | 1.0 / 1.2 | 4.5 | 17.0 | 55.0 | 47.5 | 0.54 / 0.60 |
| 1 | Kamijo et al., 2D-SSD, σ1 | 2.3 / 4.3 | 7.5 | 23.7 | 49.0 | 32.7 | – |
| 1 | Kamijo et al., 4D-SSD, σ1 | 6.1 / 8.5 | 8.1 | 22.9 | 46.6 | 33.8 | – |
| 1 | Flattened input, ring fit, σ1 | 3.9 / 14.8 | 7.1 | 19.8 | 40.3 | 31.8 | 0.50 / 0.66 |
| 1 | Blind patch, ring fit, σ1 | 4.4 / 71.3 | 5.9 | 15.7 | 32.8 | 22.4 | 0.63 / 0.91 |
| 1 | Blind patch, ring fit, σ1, full training† | 12.9 / – | 4.6 | 14.7 | 31.6 | – | 0.68 / – |
| 2 | GLRT | n.a. | 4.5 | 17.0 | 55.0 | 47.5 | 0.54 / 0.60 |
| 2 | Polar peaks, pooled | n.a. | 3.4 | 16.1 | 56.1 | 31.2 | 0.56 / 0.70 |
| 2 | Radial harmonics | n.a. | 3.9 | 15.5 | 38.1 | 30.1 | 0.60 / 0.73 |
| 2 | Flattened input, ring fit, σ1 | n.a. | 3.8 | 16.1 | 40.3 | 29.6 | 0.58 / 0.72 |
| 2 | Blind patch, ring fit | n.a. | 3.5 | 9.8 | 25.2 | 12.4 | 0.84 / 1.37 |
| 2 | Blind patch, ring fit, σ1 | n.a. | 3.1 | 11.0 | 31.9 | 21.3 | 0.73 / 0.96 |
| 2 | Blind patch, peak, σ1 | n.a. | 2.8 | 8.9 | 19.3 | 9.0 | 1.02 / > 1.5 |
| 2 | Blind patch, ring fit, σ1, full training† | n.a. | 3.2 | 9.7 | 31.1 | – | 0.77 / – |

Table S6. Real scans, ring fit pooled with $\sigma = 1$ probe pitch, blind patch / flattened input. GLRT: (100) detection fraction of the GLRT (rule 1), the chance level of the next column. Also GLRT: share of the detections (rule 2) that the GLRT also makes. Angle: share of these within 15° of the GLRT orientation (chance 17%). False alarms: in control2 with the threshold from the control band (rule 1; nominal 1%). Leak: correlation of the band sums of the second azimuthal Fourier coefficient at (100) and in control2 (real part of the normalized complex correlation, scan means removed). As-cast scans: networks trained with learning rate $1 \times 10^{-3}$ (S1.3).

| Scan | GLRT (%) | Also GLRT (%) | Angle within 15° (%) | False alarms, rule 1 (%) | Leak, r |
|---|---|---|---|---|---|
| Annealed, filtered | 59 | 88 / 88 | 87 / 84 | 4.4 / 3.9 | 0.68 / 0.16 |
| Annealed, unfiltered | 54 | 84 / 85 | 86 / 83 | 71.3 / 14.8 | 0.76 / 0.15 |
| As-cast, filtered | 25 | 53 / 66 | 71 / 81 | 11.0 / 2.8 | 0.09 / 0.03 |
| As-cast, unfiltered | 12 | 11 / 53 | 28 / 81 | 24.6 / 2.4 | 0.04 / 0.03 |

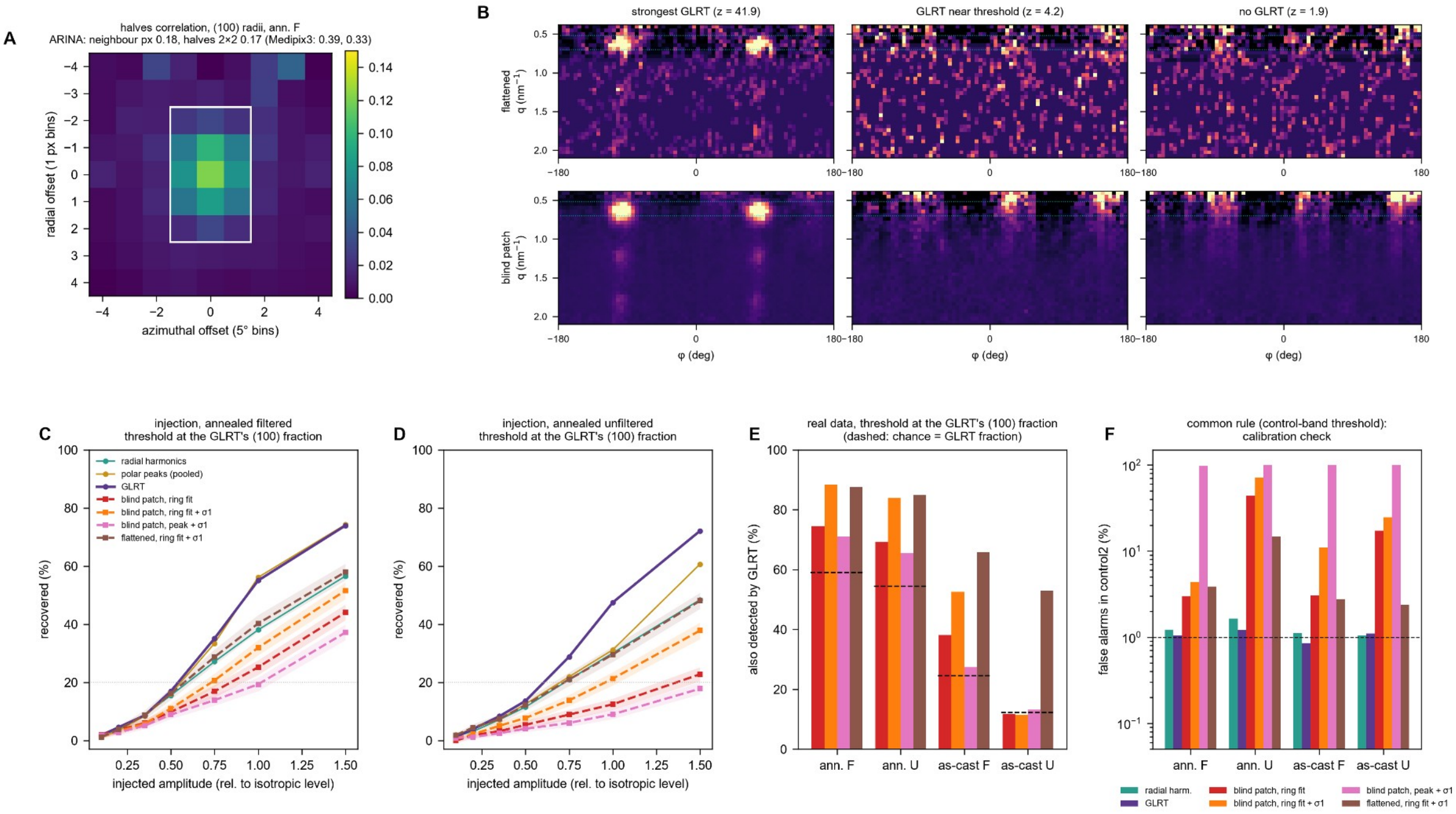



Fig. S1. Blind-patch denoiser on the P3HT:$PC_{71}BM$ scans. (a) Correlation of the noise between two binomial halves of the counts on the polar grid, at the (100) radii of the annealed F scan, versus the radial and azimuthal offset (next-pattern control subtracted); white: the hidden patch (5 × 3 bins). (b) Single patterns of the annealed F scan, flattened input (top) and blind-patch output (bottom), at the strongest GLRT detection, at a detection just above the GLRT threshold and at a pattern without GLRT detection (z: GLRT statistic); dotted lines: the (100) band. (c, d) Injection benchmark, annealed F and U, rule 2: recovery versus injected amplitude for the radial harmonics, the pooled polar peaks, the GLRT and the blind-patch scores (shaded: 95% bootstrap intervals). (e) Real scans, rule 2: share of the detections also made by the GLRT (dashed: chance level). (f) False alarms in control2 with the threshold from the control band (rule 1; dashed: nominal 1%).


\end{document}